\documentclass[runningheads]{llncs}

\usepackage[T1]{fontenc}
\usepackage[utf8]{inputenc}
\usepackage{amsmath,amssymb,mathtools}
\usepackage{graphicx}
\usepackage{booktabs}
\usepackage{array}
\usepackage{xcolor}
\usepackage{microtype}
\usepackage[colorlinks=true,linkcolor=ink,citecolor=ink,urlcolor=ink]{hyperref}

\definecolor{ink}{RGB}{27,59,90}
\definecolor{rust}{RGB}{184,66,43}

\providecommand{\doi}[1]{\href{https://doi.org/#1}{\nolinkurl{doi:#1}}}
\newenvironment{proofof}[1]{\par\medskip\noindent\textit{Proof of #1.}\ }{\par\medskip}
\newenvironment{proofsketch}[1]{\par\smallskip\noindent\textit{Proof sketch (#1).}\ }{\par\smallskip}

\newcommand{\R}{\mathbb{R}}
\newcommand{\C}{\mathbb{C}}
\newcommand{\T}{\mathbb{T}}
\newcommand{\Z}{\mathbb{Z}}
\newcommand{\B}{\mathbb{B}}
\newcommand{\E}{\mathbb{E}}
\newcommand{\Prob}{\mathbb{P}}
\newcommand{\K}{\mathcal{K}}
\newcommand{\Cclass}{\mathcal{C}}
\newcommand{\NN}{\mathcal{N}}
\newcommand{\Mset}{\mathcal{M}}
\newcommand{\QM}{\mathrm{QM}}
\newcommand{\Loj}{\mathcal{L}}
\newcommand{\eps}{\varepsilon}
\newcommand{\dd}{\mathrm{d}}
\newcommand{\ii}{\mathrm{i}}
\newcommand{\dist}{\operatorname{dist}}
\newcommand{\diam}{\operatorname{diam}}
\newcommand{\Lip}{\operatorname{Lip}}
\newcommand{\cl}{\operatorname{cl}}
\newcommand{\re}{\operatorname{Re}}
\newcommand{\im}{\operatorname{Im}}
\newcommand{\Id}{\mathrm{Id}}
\newcommand{\id}{\mathrm{id}}

\allowdisplaybreaks[2]
\begin{document}

\title{Sharp Degree Bound of Polynomial Barrier Certificates under Additive Disturbances}
\titlerunning{Sharp Degree Complexity of Polynomial Barrier Certificates}

\author{Yuxiang Zhao\inst{1} \and
        Tianqi Zhao\inst{2} \and
        Ting Gan\inst{1}}

\authorrunning{Y. Zhao et al.}

\institute{
    School of Computer Science, Wuhan University,
    Wuhan, China\\
    \email{\{yuxiangzhao,ganting\}@whu.edu.cn}
    \and
    Zhongguancun Laboratory, Beijing, China\\
    \email{zhaotq@zgclab.edu.cn}
}

\maketitle

\begin{abstract}
Polynomial barrier certificates reduce infinite-horizon safety verification of nonlinear dynamical systems to algebraic constraint solving. Qualitative converse theorems relate robust safety to the existence of barrier functions; we establish the sharp universal worst-case polynomial degree \(\Theta(\eps^{-1})\) as the disturbance radius \(\eps \downarrow 0\) across both discrete-time polynomial maps and continuous-time polynomial ODEs on compact, robustly invariant domains. Every fixed structural class admits a degree-\(O(\eps^{-1})\) barrier at radius \(\eps/2\) (with a strict inward Lie-derivative margin in continuous time), and over fixed Archimedean domains we prove self-contained, dimension-exponent-free end-to-end Putinar SOS certificate degree bounds of \(O(\eps^{-2}\log^2(2/\eps))\) (discrete) and \(O(\eps^{-3})\) (continuous) under standard constraint qualifications. Conversely, explicit families in \(\R^7\) (discrete, rational bit-length \(O(\log(1/\eps))\)) and \(\R^9\) (continuous, degree \(57\), Lipschitz \(\le 10^3\)) require degree \(\Omega(\eps^{-1})\) even for nominal (\(r=0\)) semantic invariance, and force \(m d = \Omega(\eps^{-1})\) for any \(m\)-polynomial semialgebraic or vector inductive invariant. Both lower bounds lift to quadratic dynamics in fixed dimensions (\(\le 548\) discrete; \(14{,}682\) continuous), contrasting with an \(\Omega(\eps^{-1/2})\) lower bound for planar linear rotations.

\end{abstract}

\section{Introduction}\label{sec:intro}

Barrier certificates~\cite{prajna2004safety,prajna2007framework} reduce infinite-horizon safety verification of continuous, discrete, and hybrid systems to finding a real polynomial \(B : \R^n \to \R\) whose sublevel set \(\{x \in X : B(x) \le 0\}\) contains \(I\), avoids \(U\), and is inductively invariant under perturbed trajectories---typically solved via sum-of-squares (SOS) semidefinite programming~\cite{prajna2007framework,kong2013exponential,dai2017barrier} or algebraic invariant synthesis~\cite{sankaranarayanan2008constructing,platzer2020differential}. Converse theorems construct barrier functions under hypotheses on robustness, regularity, or the time horizon~\cite{wisniewski2016converse,ratschan2018converse,liu2022converse,maghenem2023converse,maghenem2025converse,li2026converse}. For compact robustly invariant domains we quantify the degree needed to certify radius \(\eps/2\) when safety holds at radius \(\eps\). A dense degree-\(d\) template in \(\R^n\) has \(\binom{n+d}{d}\) coefficients, and certifying positivity via Putinar's Positivstellensatz adds further multiplier overhead~\cite{nie2007complexity,baldi2023effective,baldi2024degree,zhao2026sharp}. Related verification methods include vector barriers~\cite{sogokon2018vector}, \(t\)-barriers and \(k\)-inductive or closure certificates~\cite{bak2018tbarrier,anand2022kinductive,murali2024closure}, and neural barrier certificates~\cite{zhao2020synthesizing,peruffo2021automated,zhi2024unifying}. We ask: \emph{within a fixed structural class of polynomial systems, what is the sharp worst-case barrier degree as \(\eps \downarrow 0\)?}

\paragraph{Contributions.}
We establish the sharp universal rate \(\Theta(\eps^{-1})\) across discrete- and continuous-time polynomial systems (Table~\ref{tab:summary}), plus explicit end-to-end Putinar SOS bounds:
\begin{enumerate}
\item \textbf{Unified \(O_{\Cclass}(\eps^{-1})\) converse and Putinar SOS bounds (Section~\ref{sec:upper}).}
  A single Jackson-kernel lemma with constant \(J = \pi^5/16\) (Lemma~\ref{lem:jackson}) yields degree-\(O_{\Cclass}(\eps^{-1})\) barriers at radius \(\eps/2\) (or any fixed \(\theta\eps\), \(0\le\theta < 1\)) independently of dynamics degree, with an explicit \(\Omega(\eps)\) Lie-derivative margin in continuous time. Over fixed Archimedean domains, truncated smoothing, ellipsoid collar reduction, and spherical-convolution SOS lifting yield fixed-module Putinar certificates of degree \(O_{\Cclass}(\eps^{-2}\log^2(2/\eps))\) (discrete) and \(O_{\Cclass}(\eps^{-3})\) (continuous) under standard constraint qualifications (Theorem~\ref{thm:sos}).
\item \textbf{Nominal lower bounds for polynomial and Boolean separators (Sections~\ref{sec:discrete}--\ref{sec:continuous}).}
  Fixed linear/quadratic families in \(\R^7\) (discrete, 7-step normalizer, rational clock \(4^{-N}\)) and \(\R^9\) (continuous, degree \(57\), \(\Lip_X f \le 10^3\)) contain, for every small \(\eps>0\), an \(\eps\)-safe instance forcing degree \(\Omega(\eps^{-1})\) even for nominal invariance, and \(md=\Omega(\eps^{-1})\) for Boolean combinations of \(m\) degree-\(d\) predicates (Corollary~\ref{cor:semialg}).
\item \textbf{Quadratic-dynamics realizations (Section~\ref{sec:quadratic}).}
  Both lower bounds lift to quadratic dynamics (\(\deg \le 2\)) with full-dimensional noise in fixed dimension \(n_{\mathrm{q}} \le 548\) (discrete, parallel cyclic layering) and \(14{,}682\) (continuous, stabilized monomial lifting).
\item \textbf{Structural boundaries (Section~\ref{sec:boundaries}).}
  Planar contracting rotations force degree \(\Omega(\eps^{-1/2})\); global weak decrease destroys completeness at positive radius; and fixed total bit-length bounds yield constant degree ceilings.
\end{enumerate}

\begin{table}[t]
\centering
\caption{Worst-case degree bounds. The upper bounds apply to every fixed class of the indicated type. Dimensions in the second column belong to the lower-bound examples.}\label{tab:summary}
\centering\footnotesize
\begin{tabular}{@{}lccc@{}}
\toprule
Dynamics & Witness dimension & Upper at \(\eps/2\) & Lower at \(0\) \\
\midrule
Polynomial map & \(7\) & \(O_{\Cclass}(\eps^{-1})\) & \(\Omega(\eps^{-1})\) \\
Polynomial ODE & \(9\) & \(O_{\Cclass}(\eps^{-1})\) & \(\Omega(\eps^{-1})\) \\
Quadratic map & \(\le548\) & \(O_{\Cclass}(\eps^{-1})\) & \(\Omega(\eps^{-1})\) \\
Quadratic ODE & \(14{,}682\) & \(O_{\Cclass}(\eps^{-1})\) & \(\Omega(\eps^{-1})\) \\
Planar linear map & \(2\) & \(O_{\Cclass}(\eps^{-1})\) & \(\Omega(\eps^{-1/2})\) \\
\bottomrule
\end{tabular}
\end{table}

\begin{figure}[t]
\centering
\includegraphics[width=\textwidth]{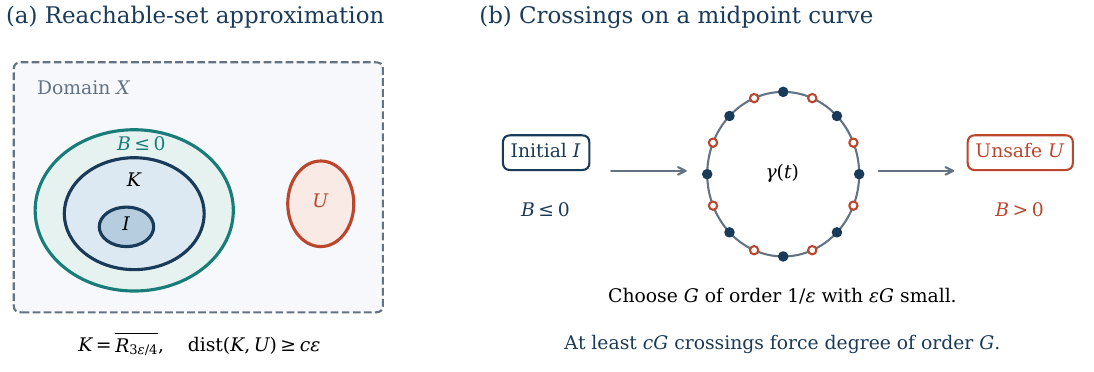}
\caption{Unified proof architecture. \textbf{(a)}~Jackson smoothing of \(\dist(\cdot,\K)\) sandwiches \(\{B\le 0\}\) between \(\K=\overline{R_{3\eps/4}}\) and \(U\) with strict radius-\((\eps/2)\) margin. \textbf{(b)}~Time-symmetric winding matches outward gain \(G\) with \(\Omega(\eps^{-1})\) alternating midpoint samples on \(\gamma(t)\).}\label{fig:overview}
\end{figure}

\paragraph{Proof Overview and Organization.}
Figure~\ref{fig:overview} summarizes our proof geometry. For \emph{upper bounds} (Fig.~\ref{fig:overview}a), we smooth \(\dist(\cdot, \K)\) for the \((3\eps/4)\)-reachable closure \(\K\) via a Jackson kernel of order \(\kappa = O(\eps^{-1})\), pairing clearance \(\dist(\K,U)=\Omega(\eps)\) with a gradient-fidelity identity \(\nabla Q = \E[D\nabla g(Y)]\) in continuous time. For \emph{lower bounds} (Fig.~\ref{fig:overview}b), generic stretching amplifies noise faster than it creates sign alternations; both constructions overcome this by \emph{time-symmetric winding} around a midpoint curve \(\gamma(t)\), matching outward noise gain \(G\) with \(\Omega(G)\) alternating midpoint samples---using exact inverse angular shears plus a checkpoint latch \(\mu\) in discrete time, and a symmetric outward clock, alternating Lorentzian pulses, and square-root triangular-wave rectification in continuous time. Section~\ref{sec:model} states the models and main results; Sections~\ref{sec:upper}--\ref{sec:boundaries} develop the upper and Putinar SOS bounds, discrete/continuous/quadratic lower bounds, and structural boundaries; Sections~\ref{sec:related}--\ref{sec:conclusion} cover related work and open problems; detailed proofs appear in Appendices~\ref{app:upper}--\ref{app:sos}.

\section{Models, Barrier Conventions, and Main Results}\label{sec:model}

Throughout, \(\|\cdot\|\) and \(\|\cdot\|_2\) denote the Euclidean norm, \(\B\) is the closed unit ball in the ambient dimension, and \(\dist(x, S) = \inf_{y \in S}\|x - y\|_2\). All state spaces \(X \subset \R^n\) and initial/unsafe sets \(I, U \subset X\) are nonempty compact semialgebraic sets.

\subsection{Discrete-Time and Continuous-Time Barrier Models}

A \emph{discrete-time instance} \((X, I, U, F)\) has a polynomial map \(F : \R^n \to \R^n\) satisfying \(F(X) + \eps\B \subset X\). A \emph{radius-\(r\) trajectory} (\(0 \le r \le \eps\)) from \(x_0 \in I\) obeys \(x_{j+1} = F(x_j) + w_j\) with \(\|w_j\|_2 \le r\); the instance is \emph{safe at radius \(r\)} if \(x_k \notin U\) for all \(k \ge 0\). A \emph{continuous-time instance} \((X, I, U, f)\) has a polynomial vector field \(f : \R^n \to \R^n\) leaving \(X\) forward invariant under all absolutely continuous solutions of \(\dot{x} = f(x) + w(t)\) with Lebesgue measurable \(\|w(t)\|_2 \le \eps\) a.e.\ (global forward existence follows from compactness); it is \emph{safe at radius \(\eps\)} if every radius-\(\eps\) trajectory from \(I\) avoids \(U\) for all \(t \ge 0\).

\begin{definition}[Polynomial Barrier Certificates]\label{def:barriers}
Let \(B : \R^n \to \R\) be a real polynomial of total degree at most \(d\) with \(B|_I \le 0\) and \(B|_U > 0\).
\begin{enumerate}
\item In \emph{discrete time}, \(B\) is a \emph{barrier at radius \(r\)} (cf.~\cite[Def.~24]{liu2022converse}) if
\begin{equation}\label{eq:disc-bar}
 x \in X,\; B(x) \le 0,\; \|w\|_2 \le r \;\implies\; B(F(x) + w) \le 0 .
\end{equation}
\item In \emph{continuous time}, \(B\) is a \emph{strict differential barrier at radius \(r\)} if
\begin{equation}\label{eq:cont-bar}
 \nabla B(x) \cdot f(x) + r\|\nabla B(x)\|_2 < 0
 \qquad (x \in X,\; B(x) = 0),
\end{equation}
and a \emph{semantic barrier at radius \(r\)} if \(\{x \in X : B(x) \le 0\}\) is forward invariant under all radius-\(r\) trajectories.
\end{enumerate}
\end{definition}

By compactness of \(\{B=0\}\cap X\), every strict differential barrier~\eqref{eq:cont-bar} is a semantic barrier at radius \(r\). Moreover, \eqref{eq:cont-bar} is equivalent to the purely polynomial condition \(\forall w \in r\B,\; \nabla B(x)\cdot(f(x)+w) < 0\) (equivalently, the pointwise conditions \(\nabla B\cdot f < 0\) and \((\nabla B\cdot f)^2 > r^2\|\nabla B\|_2^2\)) on \(\{B=0\}\cap X\), giving a first-order real-algebraic verification condition.

\subsection{Structural Classes, Main Theorem, and Semialgebraic Corollary}

A \emph{structural class} \(\Cclass\) fixes finite bounds on dimension \(n\), dynamics degree (\(\deg F\) or \(\deg f\)), diameter \(\diam(X) \le \Delta\), Lipschitz constant \(\Lip_X \le L\), separation \(\dist(I, U) \ge \sigma > 0\), and the count and degrees of the polynomial predicates defining \(X, I, U\) (over real coefficients; cf.\ Section~\ref{sec:bit}). Let \(D^{\mathrm{disc}}_{\Cclass}(\eps)\) (resp.\ \(D^{\mathrm{cont}}_{\Cclass}(\eps)\), \(D^{\mathrm{cont,sem}}_{\Cclass}(\eps)\)) denote the supremum, over domain-invariant \(\eps\)-safe instances in \(\Cclass\), of the least degree of a barrier~\eqref{eq:disc-bar} (resp.\ strict differential~\eqref{eq:cont-bar}, semantic barrier) at radius \(\eps/2\).

\begin{theorem}[Sharp Universal Degree Complexity]\label{thm:main}
Let \(\Cclass\) be any fixed structural class. Constants in the upper bounds may depend on the structural bounds. The lower-bound classes below are fixed once and for all.
\begin{enumerate}
\item[(a)] \textbf{Discrete time:} \(D^{\mathrm{disc}}_{\Cclass}(\eps) = O_{\Cclass}(\eps^{-1})\) as \(\eps \downarrow 0\). Conversely, for a fixed class \(\Cclass_0\) with \(n = 7\), \(\deg F < 4.2\cdot 10^{10}\), \(\Lip_X F \le 3\cdot 10^5\), and fixed rational \(X, I, U\), all sufficiently small \(\eps > 0\) satisfy
\[
 \frac{5 \cdot 10^{-6}}{2(3 + 2\sqrt{2})}\,\eps^{-1}
 \;\le\; D^{\mathrm{disc}}_{\Cclass_0}(\eps)
 \;\le\; C_{\Cclass_0}\,\eps^{-1},
\]
with the lower bound holding already at \(r = 0\) and witnessing maps varying only through a rational scalar \(4^{-N}\) of bit-length \(O(\log(1/\eps))\).
\item[(b)] \textbf{Continuous time:} \(D^{\mathrm{cont}}_{\Cclass}(\eps) = O_{\Cclass}(\eps^{-1})\) as \(\eps \downarrow 0\). Conversely, for a fixed class \(\Cclass_1\) with \(n = 9\), \(\deg f \le 57\), \(\Lip_X f \le 10^3\), and fixed linear/quadratic \(X, I, U\), every sufficiently small \(\eps > 0\) obeys \(c/\eps \le D^{\mathrm{cont,sem}}_{\Cclass_1}(\eps) \le D^{\mathrm{cont}}_{\Cclass_1}(\eps) \le C/\eps\), for constants \(c,C>0\) independent of \(\eps\), with the lower bound holding already for semantic barriers at \(r=0\).
\end{enumerate}
\end{theorem}

\begin{corollary}[Semialgebraic and Vector Inductive Invariants]\label{cor:semialg}
For the witnessing instances of Theorems~\ref{thm:main}, \ref{thm:disc-quad}, and~\ref{thm:cont-quad}, any nominal (\(r = 0\)) forward-invariant semialgebraic set \(S \subset X\) separating \(I\) from \(U\) and defined by a Boolean combination of \(m\) polynomials of total degree \(\le d\) (including conjunctive or vector barriers \(\bigcap_{\ell=1}^m\{B_\ell \le 0\}\)) satisfies \(m \cdot d = \Omega(\eps^{-1})\).
\end{corollary}

\begin{remark}[Verification Implications and Radius Contraction]\label{rem:algo}
In fixed dimension \(n\), a dense degree-\(d\) template has \(\binom{n+d}{n} = \Theta(\eps^{-n})\) coefficients on the hard classes, and Corollary~\ref{cor:semialg} preserves \(md = \Omega(\eps^{-1})\) across Boolean splits. Growing degree \(d = \Theta(\eps^{-1})\) places SOS synthesis outside fixed-degree~\cite{zhao2026sharp} and monomial-norm~\cite{nie2007complexity} Putinar regimes~\cite{baldi2023effective,baldi2024degree}; Section~\ref{sec:sos} addresses this directly via Theorem~\ref{thm:sos}.

Radius contraction is unavoidable even in 1D: on \(X=[-2,2]\), \(I=\{0\}\), \(U=\{1\}\) (\(0<\eps<1/2\)), both \(\dot x=1-\eps-x+w\) (reaching \(1-e^{-t}\) under \(w=\eps\)) and \(F(x)=(x+1)/2-\eps\) (reaching \(1-2^{-k}\) at step \(k\)) are robustly domain-invariant and \(\eps\)-safe, yet their reachable closures contain \(1\in U\), so no closed \(\eps\)-invariant set separates \(I\) from \(U\).
\end{remark}

\section{Unified Polynomial Upper Bounds via Jackson Smoothing}\label{sec:upper}

Both \(O_{\Cclass}(\eps^{-1})\) upper bounds smooth the Euclidean distance to the \((3\eps/4)\)-reachable closure via a fourth-power Jackson kernel~\cite{jackson1912approximation}; the first absolute moment is bounded explicitly in Appendix~\ref{app:jackson}.

\begin{lemma}[Jackson Kernel Approximation and Gradient Fidelity]\label{lem:jackson}
Let \(g : \R^n \to \R\) be \(1\)-Lipschitz on the cube \(a + [-W, W]^n\) (\(W > 0\)), and set \(J = \pi^5 / 16\). For every integer \(\kappa \ge 1\), there is a real polynomial \(Q : \R^n \to \R\) of total degree at most \(2n(\kappa - 1)\) such that, writing \(e = W n J / \kappa\):
\begin{enumerate}
\item[(i)] \textbf{Uniform value accuracy:} \(|Q(x) - g(x)| \le e\) for all \(x \in a + [-W, W]^n\) (and if \(0 \le g \le M_g\), then \(0 \le Q \le M_g\)).
\item[(ii)] \textbf{Gradient fidelity:} For every \(x \in a + [-W/2, W/2]^n\), there exist an absolutely continuous random vector \(Y\) in \(a + [-W, W]^n\) with \(\E\|Y - x\|_2 \le e\) and a diagonal random matrix \(D\) satisfying \(|D_{ii}| \le 2/\sqrt{3}\) such that
\[
 \nabla Q(x) = \E\big[D\,\nabla g(Y)\big], \qquad
 \E\|D - \Id\|_2 \le \frac{2nJ}{\kappa}, \qquad
 \|\nabla Q(x)\|_2 \le \frac{2}{\sqrt{3}}.
\]
In particular, when \(g(y) = \dist(y, \K)\) for a nonempty closed \(\K\), \(\nabla g(Y) = 0\) a.e.\ on \(Y \in \K\), and \(\nabla g(Y) = (Y - p)/\|Y - p\|_2\) for any nearest \(p \in \K\) to \(Y\) a.e.\ on \(Y \notin \K\).
\end{enumerate}
\end{lemma}

\begin{proofsketch}{full proof in Appendix~\ref{app:jackson}}
Setting \(x_i = a_i + W\cos\theta_i\) and \(Q(x) = \E[g(Y)]\) with \(Y_i = a_i + W\cos(\theta_i - t_i)\) for i.i.d.\ Jackson-kernel angles \(t_i\), splitting the moment integrals at \(\pi/\kappa\) yields \(\E|t_i| \le J/\kappa\) and \(\deg Q \le 2n(\kappa-1)\), proving~(i). On \(a + [-W/2, W/2]^n\) we have \(\sin\theta_i \ge \sqrt{3}/2\), so differentiating under the expectation gives \(D_{ii} = \sin(\theta_i - t_i)/\sin\theta_i\) with \(|D_{ii}| \le 2/\sqrt{3}\) and \(|D_{ii} - 1| \le 2|t_i|\), yielding~(ii). \qed
\end{proofsketch}

\subsection{Discrete-Time Upper Bound}

\begin{proposition}[Discrete-Time Upper Bound]\label{prop:disc-upper}
Let \((X, I, U, F)\) be domain-invariant and safe at radius \(\eps > 0\) with \(\diam(X) \le \Delta\), \(\Lip_X F \le L\), and \(\dist(I, U) \ge \sigma > 0\). Put \(s = \min\{\sigma, \eps/[4(1+L)]\}\) and \(\kappa = \lceil 8 J n \Delta / s \rceil\). Then there exists a barrier \(B\) satisfying~\eqref{eq:disc-bar} at radius \(\eps/2\) of total degree at most \(2n(\kappa - 1) = O_{\Cclass}(\eps^{-1})\).
\end{proposition}

\begin{proof}
Let \(R_{3\eps/4}\) be the set of all finite-time states reachable from \(I\) at radius \(3\eps/4\) (including \(I\)), and set \(\K = \cl(R_{3\eps/4})\). Any positive-time state \(x_k \in R_{3\eps/4}\) within distance \(\eps/4\) of some \(u \in U\) could be steered to \(u\) by adding \(u - x_k\) to the last disturbance \(w_{k-1}\) (total norm \(\le \eps\)), contradicting safety. Time \(0\) is cleared by \(\sigma\), so \(\dist(\K, U) \ge \min\{\sigma, \eps/4\} \ge s\).

Fix \(a \in X\), so \(X \subset a + [-\Delta, \Delta]^n\). Applying Lemma~\ref{lem:jackson}(i) with \(W = \Delta\) to \(g(x) = \dist(x, \K)\) yields \(Q\) of degree \(\le 2n(\kappa-1)\) with \(\|Q - g\|_\infty \le s/8\). Set \(B = Q - s/2\). Then \(B|_{\K} \le -3s/8 < 0\) and \(B|_U \ge 3s/8 > 0\). If \(x \in X\), \(B(x) \le 0\), and \(\|w\|_2 \le \eps/2\), then \(\dist(x, \K) \le 5s/8\). Picking \(x^{(i)} \in R_{3\eps/4}\) converging to a nearest point of \(\K\) to \(x\), the successor \(y = F(x) + w\) obeys
\[
 \limsup_{i \to \infty} \|y - F(x^{(i)})\|_2 \le \frac{\eps}{2} + \frac{5 L s}{8} < \frac{3\eps}{4},
\]
so \(y \in R_{3\eps/4} \subset \K\) and \(B(y) \le -3s/8 \le 0\). \qed
\end{proof}

For any fixed certified fraction \(0 \le \theta < 1\), taking reachable radius \((1+\theta)\eps/2\) and \(s = \min\{\sigma, (1-\theta)\eps/[2(1+L)]\}\) yields the same \(O_{\Cclass,\theta}(\eps^{-1})\) rate (for the domain-invariant model above).

\subsection{Continuous-Time Upper Bound with Strict Lie-Derivative Margin}

Let \((X, I, U, f)\) be robustly domain-invariant and safe at radius \(\eps \in (0, 1]\) with \(\diam(X) \le \Delta\), \(\Lip_X f \le L\), and \(\dist(I, U) \ge \sigma > 0\) (for arbitrary \(\eps > 0\), replace \(M_f = L\Delta + 1\) by \(L\Delta + \eps\)). Set \(M_f = L\Delta + 1\), \(L_e = \sqrt{n}\,L\), \(\tau = \min(1, \sigma/(4M_f))\), \(\delta = \min\{\sigma/2, \eps/[4(\tau^{-1} + L_e)]\}\), and let \(\K = \cl(R_{3\eps/4})\) be the closure of states reachable from \(I\) at radius \(3\eps/4\) (forward invariant at radius \(3\eps/4\) by concatenation and continuous dependence).

\begin{lemma}[Clearance and Proximal Normal Inequality]\label{lem:normal}
One has \(\dist(\K, U) \ge \delta\). Moreover, for every \(y \notin \K\) with nearest point \(p \in \K\) and unit normal \(v = (y - p)/\|y - p\|_2\), one has \(v \cdot f(p) \le -3\eps/4\).
\end{lemma}

\begin{proofsketch}{full proof in Appendix~\ref{app:normal}}
Time-averaging \(f\) along nominal paths as \(T \to \infty\) gives \(\|f\|_2 \le L\Delta\) on \(X\) (clearing times \(T < \tau\)). For \(T \ge \tau\), extending \(f|_X\) to a globally \(L_e\)-Lipschitz map \(\tilde{f}\) and linearly ramping any shift \(h \in \delta\B\) over \([T-\tau, T]\) uses disturbance norm \(\le \eps\), proving \(\dist(\K, U) \ge \delta\). Applying constant input \(\frac{3\eps}{4}v\) at \(p \in \K\) minimizes squared distance to \(y\) at \(t = 0\), yielding \(v \cdot f(p) \le -3\eps/4\). \qed
\end{proofsketch}

\begin{proposition}[Continuous-Time Upper Bound]\label{prop:cont-upper}
Assume \(0<\eps\le1\), and set \(W=2\Delta\), \(b=\min\{\delta/4,\; \eps/[32(1+L)]\}\), and \(\kappa=\lceil\max\{1,\; 8WnJ/b,\; 64M_fnJ/\eps\}\rceil\). Then there exists a strict differential barrier \(B\) satisfying~\eqref{eq:cont-bar} at radius \(\eps/2\) of total degree at most \(2n(\kappa - 1) = O_{\Cclass}(\eps^{-1})\).
\end{proposition}

\begin{proof}
Pick \(a \in X\), so \(X \subset a + [-W/2, W/2]^n\). Apply Lemma~\ref{lem:jackson} with \(W = 2\Delta\) and order \(\kappa\) to \(g(y) = \dist(y, \K)\), obtaining \(Q\) of degree \(\le 2n(\kappa-1)\) with \(e = W n J / \kappa \le b/8\). For \(x \in X\) and \(\|w\|_2 \le \eps/2\), Lemma~\ref{lem:jackson}(ii) writes \(\nabla Q(x)\cdot(f(x)+w) = \E[\nabla g(Y)\cdot(f(x)+w)] + \E[(D-\Id)\nabla g(Y)\cdot(f(x)+w)]\). Since \(\|\nabla g(Y)\|_2 \le 1\) a.e.\ and \(\|f(x)+w\|_2 \le M_f\), the second term is at most \(2 M_f n J / \kappa\). In the first, \(\nabla g(Y) = 0\) a.e.\ on \(Y \in \K\), while for a.e.\ \(Y \notin \K\) with nearest \(p \in \K\) and \(v = \nabla g(Y)\), \(\|x - p\|_2 \le 2\|x - Y\|_2 + g(x)\) and Lemma~\ref{lem:normal} give \(v\cdot(f(x)+w) \le -\eps/4 + L(g(x) + 2\|x-Y\|_2)\), hence
\[
 \nabla Q(x)\cdot(f(x)+w) \le -\frac{\eps}{4}\,\Prob(Y \notin \K) + L\big(g(x) + 2e\big) + \frac{2 M_f n J}{\kappa}.
\]
Put \(B = Q - b\). Then \(B|_I \le e - b < 0\) and \(B|_U \ge \delta - e - b > 0\). On \(\{B=0\}\cap X\), \(7b/8 \le g(x) \le 9b/8\), so Markov's inequality gives \(\Prob(Y \in \K) \le e/(7b/8) \le 1/7\), hence \(\Prob(Y \notin \K) \ge 6/7\). Substituting \(b \le \eps/[32(1+L)]\), \(e \le b/8\), and \(\kappa \ge 64 M_f n J/\eps\) gives \(\nabla B(x)\cdot(f(x)+w) \le (-\frac{6}{28} + \frac{11}{256} + \frac{1}{32})\eps < -\frac{\eps}{8} < 0\). Taking the supremum over \(\|w\|_2 \le \eps/2\) proves~\eqref{eq:cont-bar}. \qed
\end{proof}

As in discrete time, taking reachable radius \((1+\theta)\eps/2\) extends Proposition~\ref{prop:cont-upper} with rate \(O_{\Cclass,\theta}(\eps^{-1})\) to any fixed certified fraction \(0 \le \theta < 1\).

\subsection{Quantitative End-to-End Putinar SOS Certificates}\label{sec:sos}

Certifying degree-\(O(\eps^{-1})\) Jackson barriers via SOS programming~\cite{prajna2007framework,dai2017barrier} faces two obstructions: Chebyshev monomial coefficients grow as \(2^{\Theta(\eps^{-1})}\) (breaking coefficient-norm bounds~\cite{nie2007complexity}) while fixed-degree Putinar bounds~\cite{zhao2026sharp} hide objective-degree dependence, and~\eqref{eq:disc-bar}--\eqref{eq:cont-bar} range over \(\eps\)-dependent sets \(\{B\le 0\}\) or \(\{B=0\}\). For a tuple \(g=(g_1,\dots,g_q)\) defining \(S(g)=\{x:g_j(x)\ge 0\}\), let \(\QM_r(g)\) be the set of sums \(\sigma_0 + \sum_j \sigma_j g_j\) with \(\sigma_j\) SOS and every summand of total degree \(\le r\). Fix nonempty compact sets \(X, I, U\) (\(I, U \subset X\)) with Archimedean modules \(R^2 - \|x\|_2^2 \in \QM_{r_0}(g^S)\) (\(R>0, r_0 \ge 2\), \(S \in \{X,I,U\}\)); after scaling \(|g_j^S|\le 1\) on \(B_R=\{\|x\|_2\le R\}\), let \(\Loj \ge 1\) bound the \L{}ojasiewicz exponents on \(I, U\): \(\max_j\max(0,-g_j^S(x)) \ge c_S \dist(x, S)^{\Loj}\) (\(\Loj=1\) under standard constraint qualifications, e.g.\ boxes, polytopes, balls, and smooth intersections~\cite{baldi2023effective}).

\begin{theorem}[End-to-End Putinar SOS Barrier Degree Bounds]\label{thm:sos}
Let \((X, I, U, F)\) or \((X, I, U, f)\) belong to a fixed structural class \(\Cclass\) on fixed Archimedean sets \(X, I, U\) as above, domain-invariant and safe at radius \(\eps \in (0, 1]\). Then there exist a radius-\((\eps/2)\) barrier \(B\) of degree \(O_{\Cclass}(\eps^{-1})\) (strict differential in continuous time) and margin \(\nu_{\mathrm{sep}} = \Omega_{\Cclass}(\eps)\) certified in the fixed modules \(\QM(g^I)\), \(\QM(g^U)\), \(\QM(g^X, 1 - \|u\|_2^2)\):
\begin{enumerate}
\item \textbf{Separation:} \(-B - \nu_{\mathrm{sep}} \in \QM_{r_{\mathrm{sep}}}(g^I)\) and \(B - \nu_{\mathrm{sep}} \in \QM_{r_{\mathrm{sep}}}(g^U)\) with \(r_{\mathrm{sep}} = O_{\Cclass}(\eps^{-2\Loj}\log^2(2/\eps))\), or \(O_{\Cclass}(\eps^{-2})\) when \(I, U\) are positive-radius balls \(B(c_S, r_S)\) with \(r_S^2 - \|x-c_S\|_2^2 \in \QM_{r_0}(g^S)\).
\item \textbf{Inductiveness (no constraint qualification on \(X\)):}
  \emph{Discrete:} for scale \(s = \Theta_{\Cclass}(\eps)\) and SOS multiplier \(\sigma_B(x) = \sigma(B(x)/s)\) of degree \(2\deg B\) from the fixed degree-\(2\) square \(\sigma(t)=4(2t+1)^2\),
  \begin{equation}\label{eq:sos-disc}
   -B\big(F(x) + \tfrac{\eps}{2}u\big) - \sigma_B(x)\big(-B(x)\big) - \tfrac{s}{32} \in \QM_{r_{\mathrm{ind}}}(g^X, 1 - \|u\|_2^2),
   \quad r_{\mathrm{ind}} = O_{\Cclass}(\eps^{-2}).
  \end{equation}
  \emph{Continuous:} for a single constant quadratic collar penalty \(\lambda_B = \Theta_{\Cclass}(\eps^{-2})\),
  \begin{equation}\label{eq:sos-cont}
   -\nabla B(x)\cdot\big(f(x) + \tfrac{\eps}{2}u\big) + \lambda_B B(x)^2 - \tfrac{\eps}{24} \in \QM_{r_{\mathrm{ind}}}(g^X, 1 - \|u\|_2^2),
   \quad r_{\mathrm{ind}} = O_{\Cclass}(\eps^{-3}).
  \end{equation}
\end{enumerate}
For \(\Loj = 1\) (including all domains in Theorems~\ref{thm:main}, \ref{thm:disc-quad}, and~\ref{thm:cont-quad}), the total Putinar SDP degree is \(O_{\Cclass}(\eps^{-2}\log^2(2/\eps))\) (discrete) and \(O_{\Cclass}(\eps^{-3})\) (continuous), with dimension-independent exponent.
\end{theorem}

\begin{proofsketch}{full self-contained proof in Appendix~\ref{app:sos}}
Robust invariance of fixed \(X\) forces nonempty interior, bounding \(F, f\) and their Lipschitz constants on \(B_{2R}\). Truncating the distance to \(g_T = \min(\dist(\cdot,\K), s)\) (discrete) or \(4b\) (continuous) keeps \(B/s \in [-\frac{1}{2},\frac{1}{2}]\) (resp.\ \(B/b\in[-1,3]\), \(\|\nabla B\|_2\le 2/\sqrt{3}\)) on \(B_{2R}\). On the single Archimedean ellipsoid \(\mathcal{E}=\{(1-\|x\|_2^2/R^2)+3(1-\|u\|_2^2)\ge 0\}\supset X\times\B\) (where \(\|x\|_2\le 2R\) and \(\|\frac{\eps}{2}u\|_2\le\eps/\sqrt{3}<\frac{3\eps}{4}\)), three-term AM--GM for \(\sigma(t)=4(2t+1)^2\) (discrete) and collar splitting at \(|B|\le b/8\) (continuous) make~\eqref{eq:sos-disc}--\eqref{eq:sos-cont} strictly positive on all of \(\mathcal{E}\) with \(O_{\Cclass}(1)\) sup-norm and margins \(\Omega(1)\), \(\Omega(\eps)\). Inverting spherical convolution \((T_r F)(u) = c_r^{-1}\int_{\mathbb{S}^m}(1+u\cdot v)^r F(v)\,\dd\sigma(v)\) certifies any degree-\(D\) polynomial with \(0<\eta\le P\le M\) on \(\B^m\) in \(\Sigma_{2r}+\Sigma_{2r-2}(1-\|x\|_2^2)\) at \(r=\lceil \pi^2 m D^2 M/\eta\rceil\) (Lemma~\ref{lem:ball-putinar}), proving~\eqref{eq:sos-disc}--\eqref{eq:sos-cont} on \(\mathcal{E}\cong\B^{2n}\). For \(I, U\), Chebyshev truncation of \(2\sqrt{2M+\eta}(t^2+\delta_0^2)^{-1/4}\cdot\frac{1}{2}\operatorname{erfc}((t+\delta_0/2)/w)\) lifts positivity to \(B_R\) without sup-norm blowup (Lemma~\ref{lem:loj-lift}), giving \(r_{\mathrm{sep}}=O_{\Cclass}(\eps^{-2\Loj}\log^2(2/\eps))\). \qed
\end{proofsketch}

\section{Discrete-Time Lower Bound in Dimension Seven}\label{sec:discrete}

\begin{figure}[t]
\centering
\includegraphics[width=\textwidth]{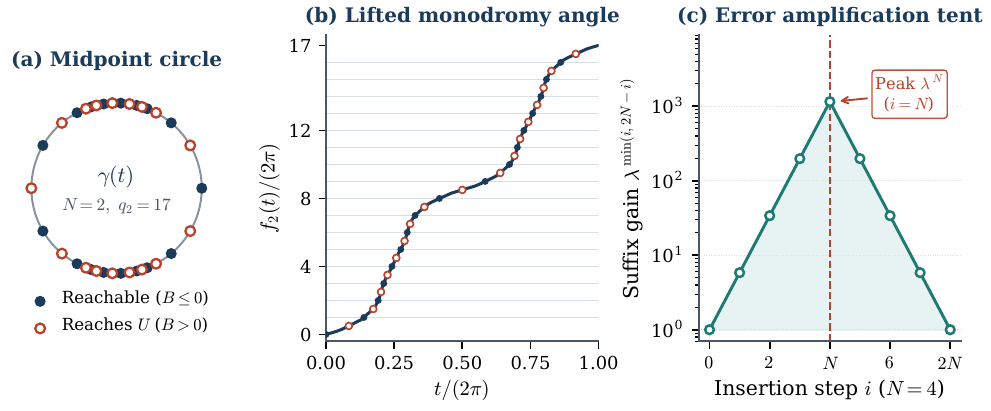}
\caption{Discrete-time construction. \textbf{(a)}~Midpoint circle \(\gamma(t)\) for \(N=2\): \(17\) reachable points from \(I\) (filled, \(B \le 0\)) alternate with \(17\) points reaching \(U\) (open, \(B > 0\)). \textbf{(b)}~Exact lifted monodromy angle \(f_2(t)/(2\pi)\) at the \(34\) sample levels \(j/2\), \(0\le j<34\). \textbf{(c)}~Factor in the suffix Lipschitz upper bound \(\lambda^{\min(i, 2N-i)}\) (\(N=4\)), peaking at \(\lambda^N\) at the midpoint.}\label{fig:discrete}
\end{figure}

We now prove the lower bound in Theorem~\ref{thm:main}(a) and the discrete part of Corollary~\ref{cor:semialg}, using a common seven-step polynomial normalizer for the angular, clock, and latch updates. Notation in this section is local: \(N \ge 2\) is the horizon, \(c = (c_1, c_2)\) is the 2D clock, and \(\mu\) is the scalar checkpoint latch. Figure~\ref{fig:discrete} visualizes the midpoint circle, lifted angle, and suffix-amplification tent.

\subsection{Time-Symmetric Angular Shears on \(\T^2\)}\label{sec:disc-angular}

For integer \(N \ge 2\), set \(\lambda = 3 + 2\sqrt{2}\), \(r_j = 4^{j + 1/2 - N}\) (\(0 \le j \le 2N\)), and \(A = \left(\begin{smallmatrix} 3 & 4 \\ 2 & 3 \end{smallmatrix}\right)\). On \(\T = \R/(2\pi\Z)\), for \(r > 0, r \ne 1\), define \(h_r(t) = \arg(e^{\ii t} + r e^{-\ii t})\), \(H_r(\theta, \phi) = (\theta + h_r(\phi), \phi)\), \(V_r(\theta, \phi) = (\theta, \phi + 2h_r(\theta))\), and \(T_r = H_r \circ V_r \circ H_r\). The first \(N\) ratios grow from \(2\cdot 4^{-N}\) to \(1/2\), and the last \(N\) run through their reciprocals \(r_{2N-1-j} = 1/r_j\) in reverse. Since \(h_{1/r} = -h_r\), symmetry gives \(T_{1/r} = T_r^{-1}\), so \(\Phi_i = T_{r_{i-1}} \circ \cdots \circ T_{r_0}\) (\(\Phi_0 = \id\)) satisfies exact nominal return \(\Phi_{2N} = \id\).

\begin{lemma}[Winding and Tightened Perturbation Growth]\label{lem:torus}
The first coordinate of \(\Phi_N^{-1}(t, 0)\) admits a continuous real lift \(f_N(t)\) with \(f_N(0) = 0\) and \(f_N(2\pi) = 2\pi q_N\), where \(q_N = (\lambda^N + \lambda^{-N})/2\). Under the quotient metric \(d_*\) induced by \(\|(a, b)\|_* = \max\{|a|/\sqrt{2},\, |b|\}\) on \(\T^2\), every nominal suffix map \(S_i = T_{r_{2N-1}} \circ \cdots \circ T_{r_i}\) (\(0 \le i \le 2N\)) has Lipschitz constant at most \(85\,\lambda^{\min(i,\, 2N - i)}\).
\end{lemma}

\begin{proofsketch}{full proof in Appendix~\ref{app:torus}}
For \(r \le 1/2\), the lift \(h_r(t) = t + \arg(1 + r e^{-2\ii t})\) shows \(T_r\) acts on lattice translations \(2\pi\Z^2\) via \(H V H = A\), so \(\Phi_N^{-1}\) induces \(A^{-N}\) with \((1,1)\)-entry \(\frac{1}{2}\operatorname{tr}(A^N) = q_N\). Since \(|h'_r| \le (1+r)/(1-r)\) and \(A(\sqrt{2},1)^\top = \lambda(\sqrt{2},1)^\top\), each step has \(d_*\)-Lipschitz constant \(\le ((1+r)/(1-r))^3\lambda\); separating \(j=N-1\) (\(r=1/2\), factor \(27\)) from \(j \le N-2\) (\(r_j \le 1/8\)) bounds every distortion subproduct by \(27 e^{8/7} < 85\), while \(S_i\) simplifies to length \(\min(i, 2N-i)\). \qed
\end{proofsketch}

\subsection{Autonomous Polynomial Realization in \(\R^7\)}\label{sec:disc-map}

Write the state as \((c, z, y, \mu) \in \R^2 \times \C^2 \times \R\) with clock \(c = (c_1, c_2)\), angular data \((z, y)\), and scalar checkpoint latch \(\mu\). All instances share the fixed compact semialgebraic sets
\begin{align}
 X &= \{\,|c| \le 1.3,\; |z| \le 1.35,\; |y| \le 1.35,\; |\mu| \le 1.3\,\}, \nonumber \\
 I &= \{\,c = (0, 1),\; \mu = 1,\; z \in [0.9, 1.1] \subset \R,\; 0.9 \le |y| \le 1.1\,\}, \label{eq:disc-sets} \\
 U &= \{\,(c, z, y, \mu) \in X : c_2 = 0,\; c_1 \ge 1/2,\; \mu = 0,\; \im z = 0,\; \re z \le -1/2\,\}. \nonumber
\end{align}

\paragraph{Unified 7-Step Normalizer and Map \(F(a)\).}
For either a scalar or \(v \in \R^2 \cong \C\), define \(\NN(v) = b_7\) (\(\deg\NN = 3^7 = 2{,}187\)) by \(b_0 = v/2\) and \(b_{\ell+1} = \frac{1}{2}(3 - |b_\ell|^2) b_\ell\) (\(0 \le \ell < 7\)). For \(a \in [0, 1/16]\) (setting \(F_N = F(4^{-N})\)), put \(\alpha = 2a\), \(\beta = a/2\), effective clock \((u, v)^\top = M c\) with \(M = \left(\begin{smallmatrix} 1 & \alpha \\ \beta & 1 \end{smallmatrix}\right)\), \(D(\zeta) = v\zeta + u\bar{\zeta}\), and \(P(s) = 1 + \frac{1}{4}(s - 1) - 2(s - 1)^3\). Update \((z, y)\) via the three shears \(\mathcal{H}, \mathcal{V}, \mathcal{H}\) (pulling \(z, y\) and the square outside \(\NN\) to keep dynamic range small) and update \((c, \mu)\) from the input state:
\begin{align}
 \mathcal{H}(z, y) &= \big(z P(|z|^2)\,\NN(D(y)),\; y\big), &
 \mathcal{V}(z, y) &= \big(z,\; y P(|y|^2)\,\NN(D(z))^2\big), \label{eq:disc-shears} \\
 c^+ &= M^{-1}\NN\big((2u,\, v/2)\big), &
 \mu^+ &= \NN\big(\mu(u - v/2)\big). \label{eq:disc-other}
\end{align}
Equations~\eqref{eq:disc-shears}--\eqref{eq:disc-other} define the polynomial family \(F(a)\), with coefficients rational in \(a\), for \(a \in [0, 1/16]\).

\begin{lemma}[Uniform Bounds and Radial Preimages]\label{lem:disc-real}
Uniformly for every \(a \in [0, 1/16]\): \(\deg F(a) \le d_0 = 41{,}917{,}988{,}479 < 4.2 \cdot 10^{10}\), \(\Lip_X F(a) \le 3 \cdot 10^5\), and \(F(a)(X) + \eps\B \subset X\) for all \(0 \le \eps \le 0.1\). Whenever \(|(u, v)| \in [0.95, 1.05]\) and either \(|u/v| \le 0.55\) or \(|v/u| \le 0.55\):
\begin{enumerate}
\item Data radii \(|z|, |y| \in [0.75, 1.25]\) remain in \([0.75, 1.25]\) across all three shears and after any additive disturbance of norm at most \(10^{-2}\).
\item For \(u, v > 0\), the angular action of \(F(a)\) on \((z, y)\) is exactly \(T_{u/v}\), and for any angles related by \(T_{u/v}\), every pair of output radii in \([0.9, 1.1]^2\) has a pair of input radii in \([0.9, 1.1]^2\).
\end{enumerate}
\end{lemma}

\begin{proofsketch}{full proof in Appendix~\ref{app:disc-real}}
On \(X\), every input to \(\NN\) has norm \(\le 2.925 < 2\sqrt{3}\) so \(|\NN|\le 1\) with no spurious zeros, while \(\max_{[0,1.35]} |r P(r^2)| < 1.17\), yielding \(X\)-invariance for \(\eps \le 0.1\) (including \(a=0\)) and chain-rule bound \(\Lip_X F(a) \le 3\cdot 10^5\). In the working clock cone, \(|\NN(D(w))|^2 > 0.992\) and endpoint signs of \(r P(r^2)\) on \([0.9, 1.1]\) give~(1)--(2). \qed
\end{proofsketch}

\subsection{Clock Anchoring and Robust Safety}\label{sec:disc-safe}

Assume the disturbance budget \(0 \le \eps \le c_* \lambda^{-N}\) with \(c_* = 5 \cdot 10^{-6}\), and write \(\widehat{r}_j = u_j/v_j\), \(\widehat{s}_j = v_j/u_j\) along a radius-\(\eps\) orbit.

\begin{lemma}[Timing and Anchoring of a Putative Unsafe Visit]\label{lem:disc-clock}
Along every radius-\(\eps\) trajectory of \(F_N\) from \(I\), the terminal clock condition \(c_2 = 0,\; c_1 \ge 1/2\) can occur only at time \(k = 2N\). If moreover \(\mu_{2N} = 0\), then \(|\widehat{r}_j - r_j| \le 6\eps\) (\(0 \le j < N\)) and \(|\widehat{s}_j - 1/r_j| \le 6\eps\) (\(N \le j \le 2N\)).
\end{lemma}

\begin{proofsketch}{full proof in Appendix~\ref{app:disc-clock}}
Coarse forward/reciprocal clock cones isolate \(\widehat{s}_j = \beta\) uniquely to \(j = 2N\). Off step \(N-1\), \(|u_j - v_j/2| > 1/3\) keeps \(|\mu_j| \ge 1/2\) forward through \(N-1\) and forces \(|\mu_j| \le \eps\) backward from \(\mu_{2N}=0\) (via \(|\NN(w)| \ge 8|w|\) for \(|w|\le0.05\)). Their collision at \(j = N-1\) anchors \(|\widehat{r}_{N-1} - 1/2| \le \eps\); contracting backward to \(0\) and forward to \(2N\) gives the \(6\eps\) bounds. \qed
\end{proofsketch}

\begin{proposition}[Discrete-Time Robust Safety]\label{prop:disc-safe}
For every \(0 \le \eps \le c_* \lambda^{-N}\) (\(c_* = 5 \cdot 10^{-6}\)), \((X, I, U, F_N)\) is safe at radius \(\eps\).
\end{proposition}

\begin{proofsketch}{full proof in Appendix~\ref{app:disc-sens}}
By Lemmas~\ref{lem:disc-real}--\ref{lem:disc-clock}, any putative radius-\(\eps\) visit to \(U\) occurs at step \(2N\) with ratio errors \(\le 6\eps\) and data radii in \([0.75, 1.25]\). One-step angular sensitivity (\(\le 105|\delta|\)) plus post-step noise \(\le 3\eps\) gives \(d_*(x_{j+1}^{\mathrm{ang}}, T_{r_j}x_j^{\mathrm{ang}}) < 640\eps\). Telescoping via Lemma~\ref{lem:torus} bounds the terminal angular error by \(108{,}800\,\eps\lambda^N\), so the first angle moves by \(< 0.77 < 1\)---contradicting initial angle \(0\) and unsafe angle \(\pi\). \qed
\end{proofsketch}

\subsection{Midpoint Circle, Proof of Theorem~\ref{thm:main}(a), and Corollary~\ref{cor:semialg}}\label{sec:disc-lower}

At step \(N-1\) the nominal ratio \(u/v=1/2\) makes the next latch \(\NN(0)=0\). Let \(c_N\) be the nominal midpoint clock and define the Euclidean circle \(\gamma(t) = (c_N, e^{\ii t}, 1, 0)\) (\(0 \le t \le 2\pi\)). Because both data radii are constant along \(\gamma\), any degree-\(d\) polynomial \(B\) restricts to a trigonometric polynomial \(B \circ \gamma\) of degree at most \(d\).

\begin{proposition}[Discrete-Time Degree Lower Bound]\label{prop:disc-lower}
Every real polynomial barrier \(B\) for \(F_N\) satisfying~\eqref{eq:disc-bar} at \(r = 0\) has total degree at least \(q_N\).
\end{proposition}

\begin{proof}
Let \(f_N\) be the lift of the first coordinate of \(\Phi_N^{-1}(t,0)\) from Lemma~\ref{lem:torus}. When \(f_N(t) \equiv 0 \pmod{2\pi}\), pulling \((t, 0)\) back through \(\Phi_N\) and pulling radii back from \((1,1)\) via Lemma~\ref{lem:disc-real}(2) exhibits an initial state in \(I\) reaching \(\gamma(t)\) in \(N\) nominal steps. When \(f_N(t) \equiv \pi \pmod{2\pi}\), evolving \(\gamma(t)\) forward \(N\) steps applies \(\Phi_N^{-1}\), keeps \(\mu = 0\), hits \(c_2 = 0\) with \(c_1 = u > 1/2\), and lands at first radius \(\ge 0.75\) and angle \(\pi\), reaching \(U\). Hence \(B \le 0\) on the first set and \(B > 0\) on the second. Successive first hitting times of levels \(j\pi\) (\(0 \le j < 2q_N\)) along the lift from \(f_N(0)=0\) to \(f_N(2\pi)=2\pi q_N\) give \(2q_N\) cyclically ordered alternating points. Subtracting \(\eta > 0\) below the minimum positive sample produces a degree-\(\le d\) trigonometric polynomial with \(\ge 2q_N\) zeros in \([0, 2\pi)\), forcing \(2d \ge 2q_N\) (via multiplication by \(e^{\ii d t}\)), i.e.\ \(d \ge q_N\). \qed
\end{proof}

\begin{proofof}{Theorem~\ref{thm:main}(a) and Corollary~\ref{cor:semialg} (Discrete)}
Proposition~\ref{prop:disc-upper} gives the upper bound. Fix \(\Cclass_0\) with \(n=7\), \(\deg F \le d_0\), \(\Delta = \sqrt{28.1}\), \(L = 3\cdot 10^5\), \(\sigma = \sqrt{421}/10\), and sets~\eqref{eq:disc-sets} (Lemma~\ref{lem:disc-real}). For \(0 < \eps \le c_*\lambda^{-2}\), pick \(N = \lfloor \log_\lambda(c_*/\eps)\rfloor \ge 2\); then \(\eps \le c_*\lambda^{-N}\) and \(q_N \ge \lambda^N/2 \ge c_*/(2\lambda\eps)\), so Propositions~\ref{prop:disc-safe}--\ref{prop:disc-lower} prove Theorem~\ref{thm:main}(a). For Corollary~\ref{cor:semialg}, let \(S \subset X\) be any nominally invariant semialgebraic separator defined by \(m\) degree-\(\le d\) polynomials \(B_1,\dots,B_m\). On the curve, replacing every predicate with \(B_\ell\circ\gamma\equiv0\) by its constant truth value, the remaining zeros \(Z \subset [0, 2\pi)\) satisfy \(|Z| \le 2md\) and partition the circle into \(2|Z|\) constant-membership pieces (points and open arcs). Separating the \(2q_N\) cyclically alternating samples forces \(2|Z| \ge 2q_N\), so \(md \ge q_N/2 = \Omega(\eps^{-1})\). \qed
\end{proofof}

\section{Continuous-Time Lower Bound in Dimension Nine}\label{sec:continuous}

\begin{figure}[t]
\centering
\includegraphics[width=\textwidth]{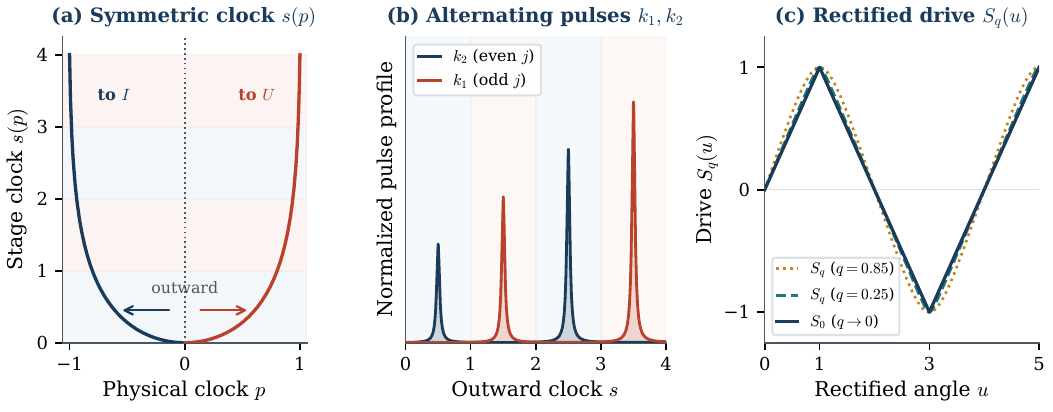}
\caption{Continuous-time construction. \textbf{(a)}~Symmetric clock \(s(p) = -\log(1 - H_m^2 p^2)\) (\(m=4\)): both arms obey identical angular ODEs outward from \(p=0\). \textbf{(b)}~Alternating Lorentzian pulses \(k_2\) (even \(j\)) and \(k_1\) (odd \(j\)); pulse widths are widened visually for legibility. \textbf{(c)}~Rectified drive \(S_q(u)\) converging to the \(1\)-Lipschitz triangular wave \(S_0(u)\). Panels (b,c) use illustrative widths and smoothing parameters; the proof uses \(q\le10^{-10}\).}\label{fig:continuous}
\end{figure}

We now prove Theorem~\ref{thm:main}(b) and the continuous half of Corollary~\ref{cor:semialg}. The outward clock \(q=a(1-h^2)\) and quartic regularization \(R_2=q^2+(1-q^2)X_0^4\) yield a field of degree \(57\) with \(\Lip_X f\le10^3\). Notation here is local: \(m \ge 4\) is an even stage count, \(\alpha \in [1, 64]\) is a scalar amplitude, \(s \ge 0\) is outward stage time, \(K_j\) are stage masses, and \(P_j = \prod_{\ell < j} K_\ell\). Figure~\ref{fig:continuous} illustrates the mechanism.

\subsection{Why Triangular-Wave Rectification? Alternating Pulsed Shears}\label{sec:cont-shears}

In an isolated shear \(u\mapsto K\sin u\), total variation over a period is \(4K\) while the maximum slope is \(K\). In period-\(2\pi\) units the crossing count therefore scales as \(2K/\pi\), up to endpoint errors. Such a fixed loss per stage would weaken the iterated lower bound. The construction below uses a drive approaching a triangular wave in period-\(4\) coordinates. Its variation per turn approaches \(4\) while its maximum slope approaches \(1\), so stage losses can be made summable.

Fix \(a = 10^{-10}\), \(\alpha \in [1, 64]\), \(q = q(s) = a e^{-s}\), \(q_j = a e^{-j}\), \(e_2 = \ii\), \(e_1 = -\ii\). For phase \(\psi\) with \(Z = e^{\ii\psi} = X_0 + \ii Y_0\), put \(R_2 = q^2 + (1 - q^2)X_0^4\) and
\begin{equation}\label{eq:aux-ode}
 k_i(q, \psi) = \frac{\alpha q^4}{q^{10} + |Z - e_i|^2}, \qquad
 \frac{\dd\theta_i}{\dd s} = k_i(q, \psi)\frac{\sin\theta_{3-i}}{\sqrt{\cos^2\theta_i + R_2}}
 \quad (i = 1, 2).
\end{equation}
For \(\psi = \pi s\), on stage \([j, j+1]\) the active coordinate is \(i = 2\) (even \(j\)) or \(i = 1\) (odd \(j\)), and \(3 - i\) is the source. Put \(K_j = \int_j^{j+1} k_i(q(s), \pi s)\,\dd s\) and \(P_j = \prod_{\ell=0}^{j-1} K_\ell\) (\(P_0 = 1\)). Uniformly in \(j \ge 0\) and \(\alpha \in [1, 64]\) (Appendix~\ref{app:cont-aux}), \(\frac{\alpha}{1200\,q_j} \le K_j \le \frac{250\,\alpha}{q_j}\) and \(\int_j^{j+1} k_{3-i}(q(s), \pi s)\,\dd s \le \alpha q_j^4\). Introduce period-\(4\) rectified coordinates \(u_i = T_q(\theta_i)\), where \(T_q(t) = c(q)\int_0^t \sqrt{\cos^2 v + q^2}\,\dd v\) and \(c(q) = 4/\int_0^{2\pi}\sqrt{\cos^2 v + q^2}\,\dd v\). As \(q \to 0\), \(S_q = \sin \circ T_q^{-1}\) converges to the \(1\)-Lipschitz triangular wave \(S_0\) taking values \(1, -1, 1\) at \(u = 1, 3, 5\) (Fig.~\ref{fig:continuous}c). With \(v_q(u) = -q\,\partial_q T_q(T_q^{-1}(u))\), system~\eqref{eq:aux-ode} becomes
\begin{equation}\label{eq:u-ode}
 u_i' = v_q(u_i) + c(q)\,k_i(q, \psi)\,\ell_i\,S_q(u_{3-i}), \qquad
 \ell_i = \frac{\sqrt{\cos^2\theta_i + q^2}}{\sqrt{\cos^2\theta_i + R_2}}.
\end{equation}
Throughout this section, unspecified \(C > 0\) are independent of \(j, m, \alpha, \eps\). For \(0 < q \le a\), elementary calculus and a one-line AM--GM estimate (Appendix~\ref{app:cont-aux}) give \(1-2q \le c(q) \le 1\), \(|T_q - T_0|, |v_q|, |S_q - S_0| \le 15q\), one-sided \(\partial_u v_q \le 2q\), \(c|S_q'| \le 1\), \(0 \le \ell_i \le 1\), \(k_i(1-\ell_i) \le \frac{1}{2}\alpha q^3\), and \(k_i|\partial_{u_i}\ell_i| \le \alpha q\).

\begin{lemma}[Sensitivity Propagation Through a Stage]\label{lem:cont-gain}
For two solutions of~\eqref{eq:u-ode} sharing \(\psi = \pi s + \beta\) with integrable right-hand-side errors of integrated sup-norm difference \(E_j\) on \([j, j+1]\), if both active and passive shifted masses deviate from their unshifted values by at most \(q_j^2\), then initial lift difference \(d_j\) evolves to \(d_{j+1} \le K_j(1 + C q_j)(d_j + E_j)\).
\end{lemma}

\begin{lemma}[Crossing Multiplication]\label{lem:cont-branches}
Starting the unshifted system~\eqref{eq:aux-ode} on \(\theta_1 = t, \theta_2 = 0\), after \(m \ge 1\) stages there exist at least \(c_b P_m\) disjoint-interior parameter intervals on each of which the last active coordinate (in period-\(4\) units) crosses from \(1 + 4l\) to \(5 + 4l\) (or conversely) for some \(l \in \Z\), where \(c_b = \prod_{j \ge 0}(1 - 10^4 q_j) > 0\).
\end{lemma}

\begin{proofsketch}{full proofs in Appendices~\ref{app:cont-aux}--\ref{app:cont-branches}}
In Lemma~\ref{lem:cont-gain}, the bounds above give diagonal rate \(O(q)\) and off-diagonal coupling \(k_i\); the active nilpotent rank-\(1\) matrix has norm \(\le 1+K_j+q_j^2\), and Gronwall on the passive entry adds factor \(1+O(q_j)\). In Lemma~\ref{lem:cont-branches}, source drift \(\le 16 q_j\) yields \(u_i^{\mathrm{end}} = u_i^{\mathrm{start}} + K_j S_0(u_{3-i}^{\mathrm{start}}) + O(K_j q_j + q_j)\); splitting each arc at \(u_{3-i}=3+4l\) produces \(\ge K_j(1 - 10^4 q_j)\) child arcs per stage. \qed
\end{proofsketch}

\subsection{Autonomous Degree-57 Vector Field in \(\R^9\)}\label{sec:cont-field}

Work in \(\R^9\) with coordinates \((p, z_0, z_1, z_2, b_1, b_2)\), where \(p\) is the physical clock, \(z_0\) is the pulse oscillator, \(z_1, z_2\) are angular carriers (\(z_i = X_i + \ii Y_i\), \(J(X,Y)=(-Y,X)\)), and \(b_1, b_2\) track \(\sqrt{X_i^2 + R_2}\). For even \(m \ge 4\) and \(\alpha \in [1, 64]\), set \(H_m = \sqrt{1 - e^{-m}}\), \(h = H_m p\), \(q = a(1 - h^2)\), \(q_h = -2ah\), and \(\nu = 10^{-16}\). All instances share the fixed sets
\begin{align}
 X &= [-3, 2] \times \{|z| \le 2\}^3 \times [-8, 8]^2, \nonumber \\
 I &= \{\,p = -1,\; z_0 = z_1 = 1,\; |z_2| = 1,\; b_i \ge 0,\; b_i^2 = X_i^2 + 1 \;(i=1,2)\,\}, \label{eq:cont-sets} \\
 U &= \{\,p = 1,\; z_0 = 1,\; z_1 = -1,\; |z_2| = 1,\; b_i \ge 0,\; b_i^2 = X_i^2 + 1 \;(i=1,2)\,\}. \nonumber
\end{align}
Put \(d_i = q^{10} + |z_0 - e_i|^2\), \(R_2 = q^2 + (1 - q^2)X_0^4\), \(E_i = b_i^2 - X_i^2 - R_2\), \(\Pi = q^2 d_1 d_2 b_1^2 b_2^2\), \(S = \nu(h+2)\Pi\), \(v = (1-h^2)S\), \(\omega_0 = 2\pi h S\), \(\omega_i = 2h S\,\frac{\alpha q^4 Y_{3-i}}{d_i b_i}\), and \(R_0 = q(1-X_0^4)q_h v - 2(1-q^2)X_0^3\omega_0 Y_0\) (\(i=1,2\)). The autonomous polynomial vector field \(f = f_{m,\alpha}\) is
\begin{equation}\label{eq:cont-field}
\begin{aligned}
 \dot{p} &= H_m^{-1}(1 - h^2)\nu(h + 2)(\Pi + E_1^2 + E_2^2), \\
 \dot{z}_i &= \omega_i J z_i + (1 - |z_i|^2) z_i \qquad (i = 0, 1, 2), \\
 \dot{b}_i &= \frac{-X_i \omega_i Y_i + R_0}{b_i} - b_i E_i \qquad (i = 1, 2),
\end{aligned}
\end{equation}
where all divisions by \(d_i, b_i\) cancel polynomially \emph{before} evaluation.

\begin{lemma}[Degree, Lipschitz, and Domain-Invariance Bounds]\label{lem:cont-box}
Every vector field \(f_{m,\alpha}\) in~\eqref{eq:cont-field} has total degree \(57\), satisfies \(\Lip_X f_{m,\alpha} \le 10^3\), and leaves \(X\) forward invariant under all measurable disturbances of a common positive radius \(\eps_0 > 0\) independent of \(m, \alpha\).
\end{lemma}

\begin{proofsketch}{full proof in Appendix~\ref{app:cont-box}}
Canceled component degrees peak at \(57\) (in \(\dot{b}_i\)). The restoring terms are \((1-|z_i|^2)z_i\) and \(-b_iE_i\). All remaining terms carry \(\nu=10^{-16}\). Bounding their derivatives after cancellation gives a total Jacobian Frobenius norm below \(475\). Strict inward margins hold on all faces (\(|z_i|=2\), \(|b_i|=8\), and \(p=-3,2\) where \(q^2 > 0 \implies \Pi+E_1^2+E_2^2 > 0\)). \qed
\end{proofsketch}

On \(\{|z_i|=1,\; E_i=0,\; b_i > 0,\; |h| < 1\}\), exact cancellation yields \(2R_0 = \dot{R}_2\) and \(\dot{b}_i = \frac{\dd}{\dd t}\sqrt{X_i^2 + R_2}\). Under the outward clock \(s = -\log(1 - h^2)\) (\(q = a e^{-s}\), \(\dd s/\dd h = 2h/(1-h^2)\)), both outward arms obey~\eqref{eq:aux-ode} identically with \(\psi = \psi_* + \pi s\), reaching \(s = m\) at \(h = \pm H_m\) in finite physical time.

\subsection{Perturbed Outward Equations and Infinite-Horizon Safety}\label{sec:cont-noise}

Write \(q_m = a e^{-m}\). By~\eqref{eq:massbound}, \(P_m \ge (1/(1200\,a))^m \exp(m(m-1)/2)\), so for \(\eps \le 1/P_m\) every threshold \(\eps \le c q_m^k\) holds automatically for all large even \(m\), uniformly in \(\alpha \in [1, 64]\).

\begin{lemma}[Perturbed Outward Equations]\label{lem:cont-physical}
For all sufficiently large even \(m\) and \(0 \le \eps \le 1/P_m\), any radius-\(\eps\) trajectory of~\eqref{eq:cont-field} from \(I\) visits \(p = 1\) at most once. Splitting at \(h = 0\) and tracing both arms outward in \(s \in [0, m]\), there is a common phase shift \(\beta\) within circular distance \(C\eps q_m^{-56}\) of \(0\) such that on each arm \(u_i = T_q(\theta_i)\) obeys~\eqref{eq:u-ode} with \(\psi = \beta + \pi s\) up to integrated sup-norm error \(\le C\eps q_{j+1}^{-80}\) on stage \(j\), meeting Lemma~\ref{lem:cont-gain}'s hypothesis on every stage.
\end{lemma}

\begin{proofsketch}{full proof in Appendix~\ref{app:cont-physical}}
On \(|h| \le H_m\), the full nominal clock velocity \(\dot h_{\rm nom}\ge c q^{27}\gg\eps\) enforces single-pass monotonicity and radial drift keeps \(||z_i|-1|\le 2\eps\). Exact cancellation gives \(|\dot{E}_i + 2b_i^2 E_i| \le C_1(\eps + \max E_\ell^2)\); since \(|\dot{q}|/q \le q^2/8\), the moving tube \(|E_i| \le C_0\eps q^{-2}\) (\(b_i \ge q/2\)) is forward invariant. Inside this tube, \(h\)-pullback errors are \(\le C\eps q^{-56}\), pinning \(\beta = \psi|_{h=0}\) and bounding stage-\(j\) errors by \(C\eps q_{j+1}^{-80}\). \qed
\end{proofsketch}

\begin{proposition}[Continuous-Time Infinite-Horizon Safety]\label{prop:cont-safe}
There exists \(c_s \in (0, 1]\) such that for all sufficiently large even \(m\), all \(\alpha \in [1, 64]\), and all \(0 \le \eps \le c_s / P_m\), the instance \((X, I, U, f_{m,\alpha})\) is safe at radius \(\eps\).
\end{proposition}

\begin{proofsketch}{full proof in Appendix~\ref{app:cont-physical}}
Splitting any putative visit to \(U\) at \(h=0\) via Lemma~\ref{lem:cont-physical} and propagating stage-\(j\) errors (\(\le C\eps q_{j+1}^{-80}\)) outward via Lemma~\ref{lem:cont-gain} bounds the endpoint lift difference at \(s=m\) by \(C_*\eps P_m\) (where the denominator grows as \(\exp(j^2/2+O(j))\) against \(q_{j+1}^{-80}\)). Taking \(c_s = \min(1, 1/(1+C_*))\) forces endpoint difference \(< 1\), contradicting \(u_1 \equiv 0\) on \(I\) and \(u_1 \equiv 2 \pmod{4}\) on \(U\). \qed
\end{proofsketch}

\subsection{Midpoint Curve, Proof of Theorem~\ref{thm:main}(b), and Corollary~\ref{cor:semialg}}\label{sec:cont-lower}

At \(p = 0\), define the fixed test curve on the positive square-root branch \(\gamma(t) = (0, 1, e^{\ii t}, 1, \sqrt{\cos^2 t + 1}, \sqrt{2})\) (\(t \in \R/(2\pi\Z)\)) in \(\R^9\). Since \(X_0 = 1\) gives \(R_2 = 1\) at both \(p = 0\) and (as \(m\) is even) \(s = m\), \(\gamma\) lies on the nominal invariant manifold and both outward arms obey the unshifted equations~\eqref{eq:aux-ode}. Because \(m\) is even, the last active coordinate is \(u_1\); by Lemma~\ref{lem:cont-branches}, at least \(c_b P_m\) disjoint-interior parameter intervals each contain interior points \(t^-\) (with \(u_1(m) \equiv 0 \pmod{4}\), reachable from \(I\) along the negative-clock arm) and \(t^+\) (with \(u_1(m) \equiv 2 \pmod{4}\), reaching \(U\) along the positive-clock arm).

For any degree-\(d\) polynomial \(B\), reducing even powers of \(\sqrt{\cos^2 t + 1}\) writes \(B(\gamma(t)) = V(t) + \sqrt{\cos^2 t + 1}\,W(t)\) (\(\deg V \le d\), \(\deg W \le d-1\)), so every zero of \(B\circ\gamma - \eta\) is a zero of the degree-\(\le 2d\) trigonometric polynomial \((V(t) - \eta)^2 - (\cos^2 t + 1)W(t)^2\). Since \(\cos^2 t + 1 = (z^4 + 6z^2 + 1)/(4z^2)\) (\(z = e^{\ii t}\)) has squarefree numerator (distinct roots \(z^2 = -3 \pm 2\sqrt{2}\)), \(V^2 - (\cos^2 t + 1)W^2 \equiv 0\) iff \(V \equiv W \equiv 0\).

\begin{proofof}{Theorem~\ref{thm:main}(b) and Corollary~\ref{cor:semialg} (Continuous)}
Proposition~\ref{prop:cont-upper} gives the upper bound. For any radius-\(0\) semantic barrier \(B\) of degree \(d\), pick \(\eta > 0\) below \(\min B(\gamma(t^+))\) over the finitely many positive samples and avoiding the \(\le 2\) values making \((V(0)-\eta)^2 - 2W(0)^2 = 0\). Then \((V-\eta)^2 - (\cos^2 t+1)W^2\) is nonzero with \(\le 4d\) roots modulo \(2\pi\) and vanishes inside each of the \(c_b P_m\) disjoint-interior intervals, forcing \(d \ge c_b P_m/4\).

Fix \(\Cclass_1\) with \(n = 9\), \(\deg f \le 57\), \(L = 10^3\), \(\Delta = \sqrt{585}\), \(\sigma = \sqrt{8}\), and fixed sets~\eqref{eq:cont-sets} (Lemma~\ref{lem:cont-box}). To cover \emph{every} small \(\eps > 0\), write \(P_m(\alpha) = \alpha^m P_m(1)\) and take the largest even \(m\) with \(P_m(1) \le c_s/\eps\). By~\eqref{eq:massbound}, \(P_{m+2}(1)/P_m(1) \le (250/a)^2 e^{2m+1} < 64^m\) for large \(m\), so \(\alpha = (c_s/(\eps P_m(1)))^{1/m} \in [1, 64]\) satisfies \(P_m(\alpha) = c_s/\eps\). Proposition~\ref{prop:cont-safe} certifies safety at radius \(\eps\), and every radius-\(0\) semantic barrier has degree \(d \ge c_b c_s/(4\eps)\), proving Theorem~\ref{thm:main}(b).

For Corollary~\ref{cor:semialg}, let \(S \subset X\) be any nominally invariant semialgebraic set separating \(I\) from \(U\), defined by \(m_p\) polynomials \(B_1, \dots, B_{m_p}\) of degree \(\le d\). After replacing identically zero restrictions in the Boolean formula by the truth values of their sign tests, the squarefree property bounds the combined zero set \(Z\) of the remaining \(B_\ell \circ \gamma\) by \(|Z| \le 4 m_p d\). Inside each of the \(c_b P_m\) crossing intervals, the closed subinterval between interior samples \(t^- \in S\) and \(t^+ \notin S\) lies strictly inside that interval; these \(c_b P_m\) closed subintervals are pairwise disjoint and each must intersect \(Z\), forcing \(4 m_p d \ge c_b P_m\) and \(m_p d = \Omega(\eps^{-1})\). \qed
\end{proofof}

\section{Realizations with Quadratic Dynamics}\label{sec:quadratic}

We now show that the sharp \(\Theta(\eps^{-1})\) rate is not an artifact of higher dynamics degree: it persists for \emph{quadratic} maps and vector fields (\(\deg \le 2\)) with full-dimensional additive disturbances. The fixed dimensions below count every coordinate receiving disturbances, including auxiliary coordinates.

\begin{theorem}[Quadratic Discrete-Time Realization]\label{thm:disc-quad}
There exist a fixed dimension \(n_{\mathrm{q}} \le 548\) and a fixed structural class \(\Cclass_{\mathrm{q}}\) of quadratic maps (\(\deg F \le 2\)) with fixed compact semialgebraic sets \(Y, I_{\mathrm{q}}, U_{\mathrm{q}}\) such that \(D^{\mathrm{disc}}_{\Cclass_{\mathrm{q}}}(\eps) = \Theta(\eps^{-1})\) as \(\eps \downarrow 0\), with the lower bound holding already at \(r = 0\).
\end{theorem}

\begin{proofsketch}{full proof in Appendix~\ref{app:disc-quad}}
Factor \(F(a)\) of Section~\ref{sec:disc-map} into \(K = 49\) parallel quadratic layers \(G_{i,a} : \R^{s_{i-1}} \to \R^{s_i}\) (\(\sum_{i=0}^{48}s_i\le548\), as counted in Appendix~\ref{app:disc-quad}), translate each layer around partial evaluations of \(x_* = ((0,1),1,1,1) \in I\) to \(g_{i,a}\), and set \(E_a(v_0,\dots,v_{K-1}) = (g_{K,a}(v_{K-1}), g_{1,a}(v_0), \dots, g_{K-1,a}(v_{K-2}))\). By Lemma~\ref{lem:disc-real} (\(a=0\)), a dyadic box-cover yields a fixed compact robust domain \(Y = \prod Y_i\). With \(I_{\mathrm{q}} = I \times \{0\}^{K-1}\) and \(U_{\mathrm{q}} = U \times \prod_{i \ge 1} Y_i\), every time residue class modulo \(K\) at block \(0\) tracks a radius-\((C_g\eps)\) orbit of \(F_N\) from \(I\), while freezing nonzero blocks at time \(KN\) embeds \(\gamma(t)\) in block \(0\). \qed
\end{proofsketch}

\begin{theorem}[Quadratic Continuous-Time Realization]\label{thm:cont-quad}
There exists a fixed structural class \(\Cclass'_{\mathrm{q}}\) of quadratic vector fields (\(\deg f \le 2\)) in fixed dimension \(|\Mset| = 14{,}682\) with fixed compact semialgebraic sets \(X', I', U'\) such that \(c/\eps \le D^{\mathrm{cont,sem}}_{\Cclass'_{\mathrm{q}}}(\eps) \le D^{\mathrm{cont}}_{\Cclass'_{\mathrm{q}}}(\eps) \le C/\eps\) as \(\eps \downarrow 0\), for constants \(c,C>0\) independent of \(\eps\), with the lower bound holding already for semantic barriers at \(r=0\).
\end{theorem}

\begin{proofsketch}{full proof in Appendix~\ref{app:cont-quad}}
Let \(\Mset \subset \Z_{\ge 0}^9 \setminus \{0\}\) be the fixed divisor-closed cover of the nonconstant monomials of \(f_{m,\alpha}\) (\(|\Mset| = 14{,}682\)). With coordinate \(y_\beta\) for \(\beta \in \Mset\), affine lift \(F_i(y)\) of \(f_i(x)\), and first index \(j\) with \(\beta_j > 0\), the stabilized quadratic ODE \(\dot{x}_i = F_i(y)\), \(\dot{y}_\beta = \sum_{i:\beta_i>0}\beta_i y_{\beta-\mathbf{e}_i} F_i(y) - (y_\beta - x_j y_{\beta-\mathbf{e}_j})\) preserves the monomial graph \(\{y_\beta = x^\beta\}\) and damps graph errors \(E_\beta = y_\beta - x^\beta\) hierarchically inside nested invariant slabs \(|E_\beta| \le t_{|\beta|}\), yielding safety at radius \(\eps\) from \(f\) at radius \(C_g\eps\) and forcing degree \(\Omega(\eps^{-1})\) by graph restriction. \qed
\end{proofsketch}

\section{Planar Rotations and Structural Boundaries}\label{sec:boundaries}

We next contrast our \(\Theta(\eps^{-1})\) law with planar linear maps and examine why inductive sublevel sets and unbounded coefficient precision are structurally essential.

\subsection{Planar Contracting Rotations (\(\Omega(\eps^{-1/2})\))}\label{sec:rotation}

\begin{figure}[t]
\centering
\includegraphics[width=\textwidth]{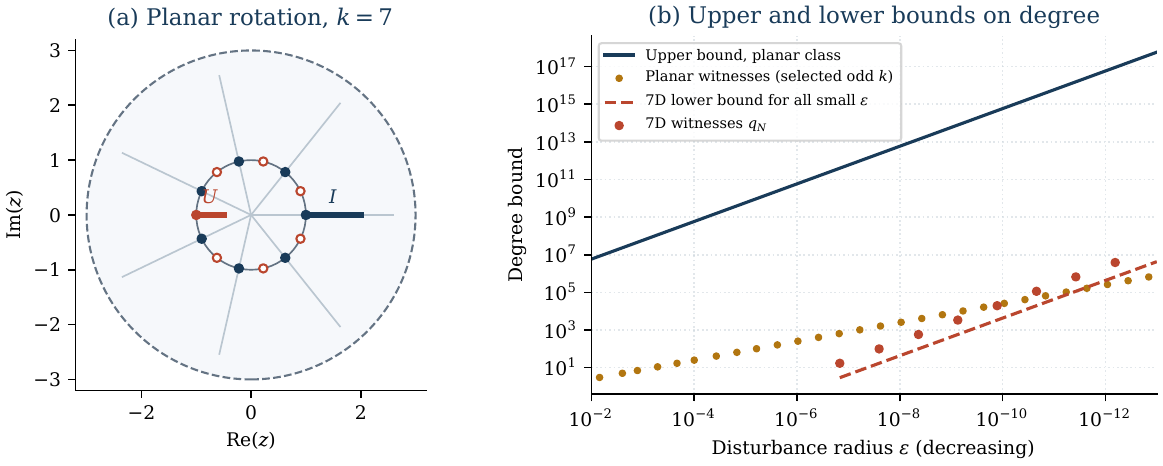}
\caption{Planar linear geometry and exact theorem-certified degree scaling. \textbf{(a)}~Planar contracting rotation (\(k = 7\)): the \(7\) nominal rays clear \(U = [-1, -1/2]\) by \(\ge 1/k\), while \(14\) reachable and backward-unsafe points alternate on the unit circle. \textbf{(b)}~Exact log--log plot of Proposition~\ref{prop:disc-upper} (\(n=2\) class, \(J=\pi^5/16\)), Proposition~\ref{prop:rot} (exact points \(\eps_k = 1/(16k^2), d \ge k\)), and Theorem~\ref{thm:main}(a) (exact \(F_N\) witnesses \(q_N\) for \(N=2,\dots,9\), \(c_* = 5\cdot 10^{-6}\)). Only selected odd-\(k\) witnesses are plotted. For other radii the planar proof uses the largest admissible odd \(k\). The upper curve uses \(\Delta=6,L=1,\sigma=3/2\).}\label{fig:landscape}
\end{figure}

\begin{proposition}[Planar Linear Lower Bound]\label{prop:rot}
There exists a fixed class of planar linear discrete-time maps with fixed \(X, I, U\) whose instances are safe at radius \(\eps > 0\) yet require every polynomial barrier---even at \(r = 0\)---to have degree \(\Omega(\eps^{-1/2})\).
\end{proposition}

\begin{proof}
For odd \(k \ge 3\), identify \(\R^2 \cong \C\) and take \(X = \{|z| \le 3\}\), \(I = [1, 2]\), \(U = [-1, -1/2]\), and \(F(z) = \rho e^{2\pi\ii/k} z\) with \(\rho = 1 - \frac{1}{4k}\). For \(\eps \le 1/(16k^2)\), \(3\rho + \eps \le 3\) gives \(F(X) + \eps\B \subset X\), and every radius-\(\eps\) orbit stays within \(\eps/(1-\rho) = 4k\eps \le 1/(4k)\) of its nominal orbit, which lies on \(k\) rays at distance \(\ge \frac{1}{2}\sin(\pi/k) \ge 1/k\) from \(U\), proving safety. On the unit circle, \(e^{2\pi\ii j/k}\) (\(0 \le j < k\)) is reachable in \(j\) steps from \(\rho^{-j} \in I\) (as \(\rho^k \ge 3/4 > 1/2\)), while \(-e^{-2\pi\ii j/k}\) reaches \(-\rho^j \in U\) in \(j\) steps. For odd \(k\) these \(2k\) points strictly alternate (Fig.~\ref{fig:landscape}a), forcing degree \(\ge k\) by Proposition~\ref{prop:disc-lower}. Taking the largest odd \(k \le 1/(4\sqrt{\eps})\) yields \(\Omega(\eps^{-1/2})\). \qed
\end{proof}

Noise accumulates as \(O(k)\) while ray spacing shrinks as \(\Theta(1/k)\), giving the sufficient condition \(\eps\le1/(16k^2)\) (Fig.~\ref{fig:landscape}b).

\subsection{Inductive Sublevel Sets vs.\ Global Monotonicity}\label{sec:monotonicity}

The following systems admit invariant sublevel sets, but requiring the polynomial value to decrease weakly at every point of such a set can destroy completeness.
\begin{itemize}
\item \emph{Discrete:} \(F(x) = 0\) on \(X = [-2, 2]\), \(I = \{0\}\), \(U = \{1\}\) is safe for \(\eps < 1\). Fix \(0<r<1\). If \(B(F(x)+w) \le B(x)\) on \(X\) (or \(\{B \le 0\}\)) for \(|w| \le r\), then \([-r, r] \subset \{B \le 0\}\) and mutual reachability forces \(B\) to be constant on \([-r, r]\), hence on \(\R\)---contradicting \(B(0) \le 0 < B(1)\).
\item \emph{Continuous:} \(\dot{x} = -x + w\) on \(X = [-2, 2]\), \(I = \{0\}\), \(U = \{1\}\) is safe for \(\eps < 1\). For \(0<r<1\), requiring \(-x B'(x) + r|B'(x)| \le 0\) on \(X\) (or on any radius-\(r\) forward-invariant sublevel set \(\{B \le 0\}\), which contains \((-r, r)\)) forces \(B' \equiv 0\) on \((-r, r)\), so \(B\) is constant on \(\R\). (Without forward invariance, \(B(x)=x^2\) satisfies the inequality on its zero sublevel \(\{0\}\), which a positive disturbance can leave.)
\end{itemize}

\subsection{Structural Complexity vs.\ Fixed Bit-Length Complexity}\label{sec:bit}

In Theorem~\ref{thm:main}(a), all sets are fixed rational and the map varies only via \(4^{-N}\) (\(O(\log(1/\eps))\) bits---exponentially smaller than the forced \(\Omega(\eps^{-1})\) degree). Conversely, imposing a fixed \emph{total input bit length} over a finite alphabet leaves only finitely many instances; for each instance safe and domain-invariant at some positive radius, choose one such radius and one barrier (Propositions~\ref{prop:disc-upper}--\ref{prop:cont-upper}) working at half that radius and below. Taking the maximum degree and minimum half-radius over the finite collection gives a uniform constant degree ceiling for all sufficiently small \(\eps\). Diverging rates thus inherently live in structural classes with varying coefficient precision.

\section{Related Work}\label{sec:related}

\paragraph{Barrier Certificates and Expressive Relaxations.}
Barrier certificates were introduced for hybrid and stochastic safety via SOS programming by Prajna, Jadbabaie, and Pappas~\cite{prajna2004safety,prajna2007framework}, alongside algebraic invariant generation~\cite{sankaranarayanan2008constructing} and complete differential-invariant axiomatizations~\cite{platzer2020differential}. Subsequent work relaxed convex Lie-derivative conditions for SOS/SMT synthesis~\cite{kong2013exponential,dai2017barrier} and extended barriers to control barrier functions~\cite{ames2017control}. To bypass the high-degree bottleneck of single scalar polynomials, verification research has explored vector barriers~\cite{sogokon2018vector}, \(t\)-barriers~\cite{bak2018tbarrier}, \(k\)-inductive barriers~\cite{anand2022kinductive}, closure certificates~\cite{murali2024closure}, and neural barrier certificates~\cite{zhao2020synthesizing,peruffo2021automated,zhi2024unifying}. Corollary~\ref{cor:semialg} applies whenever the certificate defines a nominally forward-invariant separator in the original state space by \(m\) polynomial predicates of degree at most \(d\). It gives \(md=\Omega(\eps^{-1})\) under precisely this interpretation of a vector barrier.

\paragraph{Converse Barrier Theorems.}
Converse results with different robustness assumptions and certificate regularity were obtained by Wisniewski and Sloth~\cite{wisniewski2016converse}, Ratschan~\cite{ratschan2018converse} (via reachable sets for ODEs), Liu~\cite{liu2022converse} (via robust Lyapunov theory in continuous and discrete time), Maghenem and Sanfelice~\cite{maghenem2023converse} and Maghenem and Ghanbarpour~\cite{maghenem2025converse} (for differential inclusions), and Li et al.~\cite{li2026converse} (finite-horizon time-varying certificates). The cited converse results give no matching infinite-horizon worst-case rate in the disturbance radius for the polynomial degree defined here; Propositions~\ref{prop:disc-upper}--\ref{prop:cont-upper} make the infinite-horizon converse quantitative (\(O_{\Cclass}(\eps^{-1})\)) via Jackson smoothing~\cite{jackson1912approximation} and gradient fidelity, and Theorem~\ref{thm:main} proves sharpness.

\paragraph{Certificate Degree Complexity and Effective Positivstellens\"atze.}
Peet~\cite{peet2009exponentially} proves existence of polynomial Lyapunov functions on bounded regions under exponential stability, and Peet and Papachristodoulou~\cite{peet2012converse} give an SOS Lyapunov degree bound. In contrast, Ahmadi, Krstic, and Parrilo~\cite{ahmadi2011globally} showed global non-existence on unbounded domains, Ahmadi and Jungers~\cite{ahmadi2016lower} proved unbounded Lyapunov degree for switched linear systems, and Fijalkow et al.~\cite{fijalkow2019complete} studied semialgebraic invariant synthesis for linear orbits. For SOS synthesis, Nie and Schweighofer~\cite{nie2007complexity}, Baldi and Mourrain~\cite{baldi2023effective}, and Baldi and Slot~\cite{baldi2024degree} established effective Putinar degree bounds; most recently, Zhao and Gan~\cite{zhao2026sharp} proved sharp \(O(\delta^{-1/2}\log^2(2/\delta))\) degree bounds in the positivity margin \(\delta\) (improving to \(O(\delta^{-1/2}\log(2/\delta))\) for at most two inequality generators) for fixed Archimedean quadratic modules and bounded objective degree via analytic sums of squares. Theorem~\ref{thm:main} isolates the intrinsic worst-case degree \(\Theta(\eps^{-1})\) of the barrier polynomial \(B\) itself, which forces growing objective degree and dynamic inductive sublevel sets outside fixed-degree bounds; Theorem~\ref{thm:sos} bridges this gap with dimension-exponent-free polynomial end-to-end Putinar SOS bounds.

\paragraph{Perturbation Robustness and Dynamical Complexity.}
Fr\"anzle~\cite{franzle1999analysis} studied how perturbations affect decidability in hybrid verification, Gao, Avigad, and Clarke~\cite{gao2012delta} formalized \(\delta\)-complete real decision procedures, and Blanc and Bournez~\cite{blanc2023measuring} related dynamical robustness to computational resources. Our alternating-shear crossing mechanism builds on linked twist maps~\cite{devaney1978subshifts}, refined into autonomous polynomial systems under full-dimensional additive noise where crossing multiplication matches sensitivity amplification up to absolute constants.

\section{Conclusion and Open Problems}\label{sec:conclusion}

For both time models, safety at radius \(\eps\) admits a polynomial barrier at \(\eps/2\) of degree \(O_{\Cclass}(\eps^{-1})\), certified over fixed Archimedean domains (\(\Loj = 1\)) by end-to-end Putinar SOS relaxations of degree \(O_{\Cclass}(\eps^{-2}\log^2(2/\eps))\) (discrete) and \(O_{\Cclass}(\eps^{-3})\) (continuous). Fixed quadratic families attain the \(\Omega(\eps^{-1})\) barrier-degree order even under nominal semantic invariance, and Boolean combinations obey \(md=\Omega(\eps^{-1})\).

Open problems include closing the \(\Omega(\eps^{-1/2})\)--\(O(\eps^{-1})\) gap for planar affine maps and characterizing linear-dynamics exponents by dimension; tightening the total Putinar SDP relaxation degree between our \(\Omega(\eps^{-1})\) barrier lower bound and the \(O_{\Cclass}(\eps^{-2}\log^2(2/\eps))\) / \(O_{\Cclass}(\eps^{-3})\) upper bounds of Theorem~\ref{thm:sos} (e.g., by extending analytic-SOS techniques~\cite{zhao2026sharp} to growing-degree Jackson barriers); and establishing sharp rates for controlled, stochastic, \(k\)-inductive, or closure certificates~\cite{ames2017control,anand2022kinductive,murali2024closure,zhi2024unifying}.

\bibliographystyle{splncs04}
\bibliography{references}

\newpage
\appendix

\section{Analytic Proofs for Section~\ref{sec:upper} (Upper Bounds)}\label{app:upper}

\subsection{Proof of Lemma~\ref{lem:jackson} (Jackson Approximation and Gradient Fidelity)}\label{app:jackson}

\begin{proofof}{Lemma~\ref{lem:jackson}}
Parametrize \(a + [-W, W]^n\) by \(x_i = a_i + W\cos\theta_i\) (\(\theta_i \in [0,\pi]\)), extending \(g(a_1 + W\cos\theta_1, \dots, a_n + W\cos\theta_n)\) evenly and \(2\pi\)-periodically to \(\T^n\). Let \(t_1, \dots, t_n \in [-\pi,\pi]\) be i.i.d.\ with density proportional to the fourth-power Jackson kernel
\[
 K_\kappa(t) = \left(\frac{\sin(\kappa t/2)}{\sin(t/2)}\right)^4, \qquad -\pi \le t \le \pi,
\]
extended continuously at \(0\). By the finite geometric series, \(K_\kappa\) is an even trigonometric polynomial of degree \(2(\kappa - 1)\). On \(|t| \le \pi/\kappa\), we have \(|\kappa t/2| \le \pi/2\), so \(|\sin(\kappa t/2)| \ge \kappa|t|/\pi\) while \(|\sin(t/2)| \le |t|/2\), whence \(|\sin(\kappa t/2)/\sin(t/2)| \ge 2\kappa/\pi\). Everywhere on \([-\pi,\pi]\), the ratio is bounded by \(\min(\kappa, \pi/|t|)\). Splitting the integrals at \(|t| = \pi/\kappa \le \pi\) yields
\begin{align*}
 \int_{-\pi}^{\pi} K_\kappa(t)\,\dd t
 &\ge \int_{-\pi/\kappa}^{\pi/\kappa} \left(\frac{2\kappa}{\pi}\right)^4 \dd t
 = \frac{32\kappa^3}{\pi^3}, \\
 \int_{-\pi}^{\pi} |t| K_\kappa(t)\,\dd t
 &\le 2\int_0^{\pi/\kappa} t\kappa^4\,\dd t + 2\int_{\pi/\kappa}^{\pi} t\left(\frac{\pi}{t}\right)^4 \dd t
 = 2\pi^2\kappa^2 - \pi^2 < 2\pi^2\kappa^2 .
\end{align*}
Hence \(\E|t_i| \le \frac{2\pi^2\kappa^2}{32\kappa^3/\pi^3} = \frac{\pi^5}{16\kappa} = \frac{J}{\kappa}\).

Define \(Y_i = a_i + W\cos(\theta_i - t_i)\) and \(Q(x) = \E[g(Y)]\). Evenness of \(K_\kappa\) expresses \(Q(x)\) as a linear combination of products \(\prod_{i=1}^n \cos(j_i\theta_i)\) with \(0 \le j_i \le 2(\kappa-1)\); by the Chebyshev cosine recurrence, each \(\cos(j_i\theta_i)\) is a degree-\(j_i\) polynomial in \(\cos\theta_i = (x_i - a_i)/W\), so \(\deg Q \le 2n(\kappa-1)\). Moreover, \(|Y_i - x_i| \le W|t_i|\) gives \(\E\|Y - x\|_2 \le \sum_{i=1}^n \E|Y_i - x_i| \le W n J / \kappa = e\). Since \(g\) is \(1\)-Lipschitz on \(a + [-W, W]^n\), \(|Q(x) - g(x)| \le \E|g(Y) - g(x)| \le e\), and if \(0 \le g \le M_g\) then averaging preserves \(0 \le Q \le M_g\), proving~(i).

For~(ii), every \(x \in a + [-W/2, W/2]^n\) obeys \(|\cos\theta_i| \le 1/2\), so \(\sin\theta_i \ge \sqrt{3}/2\) on \([0, \pi]\) (and \(x\) lies strictly inside \(a + (-W, W)^n\)). By one-dimensional Lipschitz differentiation and Fubini's theorem, all partial derivatives of \(g\) exist a.e.\ with \(\|\nabla g\|_2 \le 1\) a.e. Since the cosine pushforward has only finitely many critical points per period, the law of \(Y\) is absolutely continuous with respect to Lebesgue measure. Differentiating \(Y_i = a_i + W\cos(\arccos((x_i-a_i)/W) - t_i)\) gives \(\partial Y_i / \partial x_i = \sin(\theta_i - t_i)/\sin\theta_i\); bounded difference quotients justify differentiating under the expectation, giving \(\nabla Q(x) = \E[D\nabla g(Y)]\) with diagonal \(D_{ii} = \sin(\theta_i - t_i)/\sin\theta_i\). Because \(\sin\theta_i \ge \sqrt{3}/2 > 1/2\) and \(|\sin(\theta_i - t_i) - \sin\theta_i| \le |t_i|\), we obtain \(|D_{ii}| \le 2/\sqrt{3}\) (hence \(\|D\|_2 \le 2/\sqrt{3}\) and \(\|\nabla Q(x)\|_2 \le \E[\|D\|_2\|\nabla g(Y)\|_2] \le 2/\sqrt{3}\)) and \(|D_{ii} - 1| \le 2|t_i|\), giving \(\E\|D - \Id\|_2 \le \sum_{i=1}^n \E|D_{ii} - 1| \le 2nJ/\kappa\). Finally, wherever \(\nabla g(y)\) exists for \(g(y) = \dist(y,\K)\), it vanishes on \(\K\) by minimality, and for \(y \notin \K\) with nearest \(p \in \K\), differentiating the touching upper bound \(z \mapsto \|z - p\|_2\) along each coordinate yields \(\nabla g(y) = (y - p)/\|y - p\|_2\). \qed
\end{proofof}

\subsection{Proof of Lemma~\ref{lem:normal} (Clearance and Proximal Normal Inequality)}\label{app:normal}

\begin{proofof}{Lemma~\ref{lem:normal}}
For any nominal solution \(x(t)\) starting at \(x \in X\), comparing \(f(x)\) with \(\frac{1}{T}\int_0^T f(x(t))\,\dd t = \frac{x(T) - x}{T}\) gives
\[
 \|f(x)\|_2 \le \frac{1}{T}\int_0^T \|f(x) - f(x(t))\|_2\,\dd t + \frac{\|x(T) - x\|_2}{T} \le L\Delta + \frac{\Delta}{T}.
\]
Letting \(T \to \infty\) yields \(\|f(x)\|_2 \le L\Delta\) on \(X\), so every radius-\(\eps\) (\(\eps \le 1\)) trajectory has speed at most \(M_f = L\Delta + 1\). Thus any endpoint reached at time \(T < \tau \le \sigma/(4M_f)\) stays within \(\sigma/4\) of \(I\), hence at distance at least \(3\sigma/4 > \delta\) from \(U\).

Extend \(f|_X\) to a globally \(L_e\)-Lipschitz map \(\tilde{f} : \R^n \to \R^n\) via \(\tilde{f}_i(x) = \inf_{z \in X}(f_i(z) + L\|x - z\|_2)\). For any admissible input from \(X\), uniqueness of solutions implies that trajectories of \(\tilde{f}\) coincide with those of \(f\). Given a radius-\((3\eps/4)\) trajectory \(x(t)\) from \(I\) of duration \(T \ge \tau\) and any \(h \in \delta\B\), set \(\tilde{x}(t) = x(t) + \eta(t) h\) where \(\eta(t) = 0\) on \([0, T-\tau]\) and \(\eta(t) = (t - (T-\tau))/\tau\) on \([T-\tau, T]\). In \(\dot{\tilde{x}} = \tilde{f}(\tilde{x}) + \tilde{w}\), the required disturbance \(\tilde{w}(t) = w(t) + \dot{\eta}(t) h + \tilde{f}(x(t)) - \tilde{f}(\tilde{x}(t))\) obeys
\[
 \|\tilde{w}(t)\|_2 \le \frac{3\eps}{4} + (\tau^{-1} + L_e)\delta \le \eps \quad \text{a.e.}
\]
Since \(\tilde{x}(0) \in I \subset X\) and \(X\) is invariant at radius \(\eps\), \(\tilde{x}\) remains in \(X\) and is an admissible radius-\(\eps\) trajectory of \(f\), so \(x(T) + h \notin U\). Taking closures gives \(\dist(\K, U) \ge \delta\).

For the normal inequality, start at \(p \in \K\) with constant input \(w \equiv \frac{3\eps}{4}v\). Forward invariance of \(\K\) at radius \(3\eps/4\) keeps the solution \(z(t)\) in \(\K\), so \(\|z(t) - y\|_2^2\) is minimized at \(t = 0\). Differentiating at \(t = 0^+\) gives \(2(p - y)\cdot(f(p) + \frac{3\eps}{4}v) \ge 0\), and dividing by \(2\|y - p\|_2\) yields \(v\cdot f(p) \le -3\eps/4\). \qed
\end{proofof}

\section{Full Technical Proofs for Section~\ref{sec:discrete} (Discrete Lower Bound)}\label{app:discrete}

\subsection{Proof of Lemma~\ref{lem:torus} (Winding and Tightened Distortion)}\label{app:torus}

\begin{proofof}{Lemma~\ref{lem:torus}}
For \(0 < r \le 1/2\), choose the continuous lift \(h_r(t) = t + \arg(1 + r e^{-2\ii t})\) using the principal argument in the right half-plane; it satisfies \(h_r(0) = 0\) and \(h_r(t + 2\pi) = h_r(t) + 2\pi\). Thus a lift of \(T_r = H_r \circ V_r \circ H_r\) carries lattice translations \(2\pi k\) (\(k \in \Z^2\)) to \(2\pi A k\), since \(H V H = A\) for \(H = \left(\begin{smallmatrix}1&1\\0&1\end{smallmatrix}\right)\) and \(V = \left(\begin{smallmatrix}1&0\\2&1\end{smallmatrix}\right)\). Hence \(\Phi_N^{-1}\) induces \(A^{-N}\) on translations; as \(\det A = 1\) and the eigenvalues of \(A\) are \(\lambda, \lambda^{-1}\), the \((1,1)\) entry of \(A^{-N}\) equals \(\frac{1}{2}\operatorname{tr}(A^N) = q_N\), proving the lift formula.

Differentiating gives \(|h'_r(t)| \le (1+r)/(1-r)\), so the entrywise absolute Jacobian of \(T_r\) (and of \(T_{1/r} = T_r^{-1}\), since \(h_{1/r} = -h_r\)) is bounded entrywise by \(((1+r)/(1-r))^3 A\). Since \(A(\sqrt{2}, 1)^\top = \lambda(\sqrt{2}, 1)^\top\), the operator norm induced by \(\|\cdot\|_*\) is at most \(((1+r)/(1-r))^3\lambda\), which descends to the quotient metric \(d_*\). Separating \(j = N-1\) (\(r = 1/2\), distortion \(3^3 = 27\)) from \(j \le N-2\) (\(r_j \le 1/8\), where \((1+r)/(1-r) \le 1 + \frac{16}{7}r\) and \(\sum_{j \le N-2} r_j < 1/6\)) bounds every distortion subproduct by \(27\exp(3\cdot\frac{16}{7}\cdot\frac{1}{6}) = 27 e^{8/7} < 85\). Finally, cancellations give \(S_i = \Phi_i^{-1}\) for \(i \le N\) (length \(i\)), while for \(i > N\), \(S_i\) has length \(2N - i\). \qed
\end{proofof}

\subsection{Proof of Lemma~\ref{lem:disc-real} (Unified 7-Step Normalizer and Bounds)}\label{app:disc-real}

\begin{proofof}{Lemma~\ref{lem:disc-real}}
Let \(g(x) = \frac{1}{2}(3x - x^3)\). On \([0, \sqrt{3}]\), \(g\) is nonnegative, strictly increasing on \([0, 1]\) with maximum \(g(1) = 1\), and strictly decreasing on \([1, \sqrt{3}]\). For any \(a \in [0, 1/16]\), we have \(\alpha = 2a \le 1/8\), \(\beta = a/2 \le 1/32\), \(\|M - \Id\|_2 \le 1/8\), \(\|M\|_2 \le 9/8\), and \(\|M^{-1}\|_2 \le 8/7\). On \(X = \{|c|\le 1.3, |z|,|y|\le 1.35, |\mu|\le 1.3\}\):
\begin{align*}
 |(u, v)| &\le \tfrac{9}{8}(1.3) = 1.4625, &
 |D(w)| &\le \sqrt{2}\,|(u, v)|\,|w| \le 2.793, \\
 |(2u, v/2)| &\le 2|(u, v)| \le 2.925, &
 |\mu(u - v/2)| &\le 1.3\sqrt{\tfrac{5}{4}}\,|(u, v)| \le 2.126 .
\end{align*}
Hence every input \(w\) passed to \(\NN\) on \(X\) satisfies \(|b_0| = |w|/2 \le 1.4625 < \sqrt{3}\), so \(0 < g(|b_0|) \le 1\) when \(w \ne 0\), and all subsequent iterates stay in \([0, 1]\). In particular, \(|\NN(w)| \le 1\) everywhere on \(X\) and \(\NN\) preserves the direction of every nonzero input without spurious zeros.

Let \(f_{\mathrm{rad}}(r) = r P(r^2) = r(1 + \frac{1}{4}(r^2-1) - 2(r^2-1)^3)\). Interval evaluation on the rational cells \([j/1000,(j+1)/1000]\), \(0\le j<1350\), using \(t=r^2-1\), \(P=1+t/4-2t^3\), and \(f_{\rm rad}^{\prime}=P+2r^2(1/4-6t^2)\) (see the accompanying script), gives \(f_{\mathrm{rad}} > 0\) on \((0, 1.35]\) and \(\max_{[0, 1.35]} f_{\mathrm{rad}}(r) < 1.17\). Thus on \(X\), \(|z^+|, |y^+| < 1.17 \le 1.35 - 0.18\), \(|c^+| \le 8/7 < 1.15 \le 1.30 - 0.15\), and \(|\mu^+| \le 1 \le 1.30 - 0.30\), proving \(F(a)(X) + \eps\B \subset X\) for all \(0 \le \eps \le 0.1\) (uniformly for \(a \in [0, 1/16]\)).

For the degree bound: \(\deg\NN = 3^7 = 2{,}187\), \(\deg(z P(|z|^2)) = 7\), and \(\deg D(y) = 2\). Hence after the first \(\mathcal{H}\), \(\deg z_1 \le 7 + 2\cdot 2187 = 4{,}381\); after \(\mathcal{V}\), \(\deg y_1 \le 7 + 2\cdot 2187(1 + 4381) = 19{,}166{,}875\); after the second \(\mathcal{H}\), \(\deg z_2 \le 7\cdot 4381 + 2187(1 + 19166875) = 41{,}917{,}988{,}479 = d_0\).

For the Lipschitz bound on \(X\): on \(|b| \le 1.4625\), the radial and tangential eigenvalues of \(Dg(b)\) are \(\frac{1}{2}(3 - 3|b|^2)\) and \(\frac{1}{2}(3 - |b|^2)\), bounded in magnitude by \(1.71\); for steps \(\ell \ge 1\), \(|b_\ell| \le 1\) gives \(\|Dg(b_\ell)\|_2 \le 3/2\). Thus \(\|D\NN\|_2 \le \frac{1}{2}(1.71)(3/2)^6 < 10\). For \(w \mapsto w P(|w|^2)\) on \(|w| \le 1.35\), both radial derivative \(|f'_{\mathrm{rad}}(r)|\) and tangential factor \(|P(r^2)|\) are bounded by \(14\). For \(D(w) = vw + u\bar{w}\) as a function of \((c, w)\) on \(X\), \(\|\partial_w D\|_2 \le |u|+|v| \le 2.07\) and \(\|\partial_c D\|_2 \le \|M\|_2\sqrt{2}(1.35) \le 2.15\), giving \(\|D(D(w))\|_2 < 3\) and \(\|D(\NN(D(w)))\|_2 < 30\). Since intermediate outputs satisfy \(|z_1|, |y_1| < 1.17 < 1.35\), the extended shears obey \(\|D\mathcal{H}_{\mathrm{ext}}\|_2 \le \sqrt{(14 + 1.17\cdot 30)^2 + 1} < 50\) and \(\|D\mathcal{V}_{\mathrm{ext}}\|_2 \le \sqrt{(14 + 1.17\cdot 60)^2 + 1} < 85\). The clock and latch derivatives have norms below \(26\) and \(33\), respectively. Combining the three shears and two separate outputs gives \[\|DF(a)\|_2 \le \sqrt{(50\cdot 85\cdot 50)^2 + 26^2 + 33^2} < 3 \cdot 10^5.\] Convexity of \(X\) gives \(\Lip_X F(a) \le 3 \cdot 10^5\).

In the working clock region (\(|(u,v)| \in [0.95, 1.05]\), \(\min(|u/v|, |v/u|) \le 0.55\)), for \(|w| \in [0.75, 1.25]\) we have
\[
 |D(w)| \in \left[0.95\,\frac{1 - 0.55}{\sqrt{1 + 0.55^2}}\cdot 0.75,\; 1.05\,\frac{1 + 0.55}{\sqrt{1 + 0.55^2}}\cdot 1.25\right] \subset [0.28, 1.79].
\]
Exact rational evaluation of 7 iterates from \(0.28/2 = 0.14\) gives \(|\NN(D(w))| > 0.996\), hence \(|\NN(D(w))|^2 > 0.992\). On \([0.75, 1.25]\), \(0.992\,f_{\mathrm{rad}}(r) \in [0.77, 1.17] \subset [0.75 + 0.01, 1.25 - 0.01]\), proving~(1). Positive radial factors preserve angles, so for \(u, v > 0\) the angular update is \(T_{u/v}\). Finally, \(f_{\mathrm{rad}}(0.9) < 0.870 < 0.9\) and \(0.992\,f_{\mathrm{rad}}(1.1) > 1.12 > 1.1\); by the intermediate value theorem, holding the unchanged radius fixed sweeps every target radius in \([0.9, 1.1]\). Applying this in reverse shear order proves~(2). \qed
\end{proofof}

\subsection{Proof of Lemma~\ref{lem:disc-clock} (Timing and Anchoring)}\label{app:disc-clock}

\begin{proofof}{Lemma~\ref{lem:disc-clock}}
Since \(\|M\|_2 \le 9/8\), the additive disturbance on \((u, v)\) is at most \(2\eps\). Initially \(|(u_0, v_0)| = \sqrt{1 + \alpha^2} \in [0.95, 1.05]\). Whenever \(|(u_j, v_j)| \in [0.95, 1.05]\), we have \(|(2u_j, v_j/2)| \in [0.475, 2.10]\), where exact evaluation gives \(|\NN((2u_j, v_j/2))| > 0.9999\), so the undisturbed next effective clock has norm in \([0.9999, 1]\); induction preserves \(|(u_j, v_j)| \in [0.95, 1.05]\) for all \(j \ge 0\).

First track the ratios without \(\mu\). While \(v_j > 0\) and \(|\widehat{r}_j| \le 0.55\), the undisturbed next ratio is \(4\widehat{r}_j\) with denominator at least \(0.9999/\sqrt{1 + 2.2^2} > 0.41\). Perturbing numerator and denominator by \(\le 2\eps\) introduces a ratio error \(\le 2\eps(1 + 2.2)/(0.41 - 2\eps) < 16\eps\) and keeps \(v_{j+1} > 0\). From \(\widehat{r}_0 = r_0\), induction gives
\begin{equation}\label{eq:app-rough1}
 |\widehat{r}_j - r_j| \le \frac{16}{3}\,4^j\eps \qquad (0 \le j \le N),
\end{equation}
which stays below \(0.01\) under \(\eps \le c_*\lambda^{-N}\) (as \(4^N\eps < c_* = 5\cdot 10^{-6}\)), closing the induction for \(j < N\) and giving \(\widehat{r}_N > 1.99\) and \(|\widehat{s}_N - 1/2| < 0.01\).

For \(j \ge N\), maintain \(u_j > 0\) and \(|\widehat{s}_j| \le 0.55\). Here the nominal next reciprocal ratio is \(\widehat{s}_j/4\) with denominator \(\ge 0.9999/\sqrt{1 + (0.55/4)^2} > 0.99\), giving ratio error \(< 3\eps\) and forward invariance of the cone:
\begin{equation}\label{eq:app-rough2}
 \Big|\widehat{s}_j - \frac{1}{2}\,4^{-(j-N)}\Big| \le 0.01\,4^{-(j-N)} + 4\eps \qquad (j \ge N).
\end{equation}
Before time \(N\), the terminal ray would require \(\widehat{r}_j = 1/\beta > 0.55\); from \(N\) onward it requires \(\widehat{s}_j = \beta\). The nominal term equals \(\beta\) at \(j = 2N\), is \(\ge 4\beta\) earlier, and is \(\le \beta/4\) later, while the first error term in~\eqref{eq:app-rough2} is \(2\%\) of the nominal term and the second is at most \(8c_*\beta\), isolating the terminal clock ray uniquely to \(j = 2N\).

Now assume \(\mu_{2N} = 0\). By~\eqref{eq:app-rough1}--\eqref{eq:app-rough2}, \(|\widehat{r}_j| \le 0.14\) for \(j \le N-2\) and \(|\widehat{s}_j| \le 0.55\) for \(j \ge N\). With \(|(u_j, v_j)| \ge 0.95\), this gives \(|u_j - v_j/2| > 1/3\) for all \(j \ne N-1\). Starting from \(\mu_0 = 1\), for \(j \le N-2\) we have \(|\mu_j(u_j - v_j/2)| \ge 1/6\), where \(|\NN(1/6)| > 0.92\), preserving \(|\mu_j| \ge 1/2\) up to \(j = N-1\). For backward induction, on \([0, 0.05]\) all seven iterates of \(\NN\) remain in \([0, 1]\), so \(|\NN(w)|/|w|\) decreases with \(|w|\) and exceeds \(8\) at \(0.05\), while \(|\NN(w)| > 0.40\) on \([0.05, 2.13]\). Thus \(|\mu_{j+1}| \le \eps\) implies \(|\NN(\mu_j(u_j - v_j/2))| \le 2\eps < 0.40\), forcing \(|\mu_j(u_j - v_j/2)| \le 2\eps/8 = \eps/4\), hence \(|\mu_j| \le 3\eps/4 \le \eps\) for \(N \le j < 2N\).

At \(j = N-1\), combining \(|\mu_{N-1}| \ge 1/2\) with \(|\mu_{N-1}(u_{N-1} - v_{N-1}/2)| \le \eps/4\) yields \(|u_{N-1} - v_{N-1}/2| \le \eps/2\). Since \(v_{N-1} \ge 0.95/\sqrt{1 + 0.55^2} > 0.83\), this anchors \(|\widehat{r}_{N-1} - 1/2| \le 0.61\eps < \eps\). Propagating \(\widehat{r}_{j+1} = 4\widehat{r}_j + O(16\eps)\) backward from \(N-1\) contracts by \(4\) per step (fixed point \(16\eps/3 < 6\eps\)), giving \(|\widehat{r}_j - r_j| \le 6\eps\) for \(0 \le j < N\). One forward step from the anchor gives \(|\widehat{r}_N - 2| \le 4\eps + 16\eps = 20\eps\); since \(\widehat{r}_N > 1.99\) by~\eqref{eq:app-rough1}, \(|\widehat{s}_N - 1/2| = |\widehat{r}_N - 2|/(2\widehat{r}_N) < 5.1\eps < 6\eps\). Propagating the reciprocal recurrence forward contracts by \(4\) with error \(< 3\eps\), maintaining \(|\widehat{s}_j - 1/r_j| \le 6\eps\) for \(N \le j \le 2N\). \qed
\end{proofof}

\subsection{Proof of Proposition~\ref{prop:disc-safe} (Angular Sensitivity and Telescoping)}\label{app:disc-sens}

\begin{proofof}{Proposition~\ref{prop:disc-safe}}
Suppose a radius-\(\eps\) trajectory from \(I\) reaches \(U\). By Lemma~\ref{lem:disc-clock}, it hits \(U\) at step \(2N\) with ratio errors \(\le 6\eps\), while Lemma~\ref{lem:disc-real}(1) keeps \(|z_j|, |y_j| \in [0.75, 1.25]\). In the first cone (\(j < N\)) the shear angle is \(h_b(t) = \arg(e^{\ii t} + b e^{-\ii t})\) with \(b = \widehat{r}_j\); in the second (\(j \ge N\)) it is \(\arg(e^{-\ii t} + b e^{\ii t}) = -h_b(t)\) with \(b = \widehat{s}_j\). For \(|b| \le 0.55\):
\[
 |h'_b(t)| \le \frac{1 + 0.55}{1 - 0.55} = \frac{31}{9}, \qquad
 |\partial_b h_b(t)| \le \frac{1}{1 - 0.55} = \frac{20}{9}.
\]
In the sup norm on \(\T^2\), \(\Lip_\infty(H_b) \le 1 + \frac{31}{9} = \frac{40}{9}\) and \(\Lip_\infty(V_b) \le 1 + \frac{62}{9} = \frac{71}{9}\). Differentiating \(H_b \circ V_b \circ H_b\) with respect to \(b\) gives
\[
 \|\partial_b(H_b \circ V_b \circ H_b)\|_\infty
 \le \frac{20}{9} + \frac{40}{9}\cdot\frac{40}{9} + \frac{40}{9}\cdot\frac{71}{9}\cdot\frac{20}{9}
 = 72820/729 < 100 < 105 .
\]
Integrating along the parameter segment between nominal and actual ratio bounds the angular shear error in \(d_* \le \|\cdot\|_\infty\) by \(105|\delta|\), and since radii stay \(\ge 0.75 - \eps > 1/3\), post-step additive noise shifts either angle by at most \(3\eps\). Writing \(x_j^{\mathrm{ang}} \in \T^2\) for the angles of \((z_j, y_j)\), each step obeys \(d_*(x_{j+1}^{\mathrm{ang}}, T_{r_j} x_j^{\mathrm{ang}}) \le 105(6\eps) + 3\eps < 640\eps\). Telescoping via nominal suffixes \(S_i\) (\(S_{i-1} = S_i \circ T_{r_{i-1}}\), \(S_0 = \id\)) and Lemma~\ref{lem:torus},
\[
 d_*(x_{2N}^{\mathrm{ang}},\, x_0^{\mathrm{ang}})
 \le 640 \cdot 85\,\eps \sum_{i=1}^{2N} \lambda^{\min(i, 2N-i)}
 \le 108{,}800\,\eps\,\lambda^N ,
\]
using \(1 + 2/(\lambda - 1) < 2\). The circular distance of the first angle is at most \(\sqrt{2}\) times this bound, strictly below \(0.77 < 1\) for \(\eps \le 5\cdot 10^{-6}\lambda^{-N}\)---contradicting initial angle \(0\) and unsafe angle \(\pi\). \qed
\end{proofof}

\section{Full Technical Proofs for Section~\ref{sec:continuous} (Continuous Lower Bound)}\label{app:continuous}

\subsection{Auxiliary Bounds and Proof of Lemma~\ref{lem:cont-gain}}\label{app:cont-aux}

\paragraph{Stage-Mass Bounds.}
We show uniformly in \(j \ge 0\) and \(\alpha \in [1, 64]\) that
\begin{equation}\label{eq:massbound}
 \frac{\alpha}{1200\,q_j} \le K_j \le \frac{250\,\alpha}{q_j}, \qquad
 \int_j^{j+1} k_{3-i}(q(s), \pi s)\,\dd s \le \alpha q_j^4 .
\end{equation}
On stage \([j, j+1]\), the active pulse peaks at \(s_c = j + 1/2\) where \(Z = e_i\). For the lower bound, integrate over \(|s - s_c| \le q_j^5/20\): there \(|Z - e_i|^2 \le \pi^2 (q_j^5/20)^2 < q_j^{10}\), \(q(s)^{10} \le q_j^{10}\) (so denominator \(\le 2 q_j^{10}\)), and numerator \(\ge \alpha e^{-4} q_j^4\), giving \(K_j \ge \frac{q_j^5}{10}\cdot\frac{\alpha e^{-4} q_j^4}{2 q_j^{10}} = \frac{\alpha e^{-4}}{20 q_j} > \frac{\alpha}{1200 q_j}\). For the upper bound, \(|Z - e_i|^2 \ge 4(s - s_c)^2\) and \(q(s)^{10} \ge e^{-10} q_j^{10}\), so integrating \(\alpha q_j^4/(e^{-10} q_j^{10} + 4(s - s_c)^2)\) over \(\R\) yields \(K_j \le \frac{\pi e^5}{2}\frac{\alpha}{q_j} < \frac{250\alpha}{q_j}\). For the passive coordinate, \(|Z - e_{3-i}|^2 \ge 2\), giving integral \(\le \alpha q_j^4\).

\paragraph{Rectification and AM--GM Bounds.}
We verify for all \(0 < q \le a\) that
\begin{align}
 &1 - 2q \le c(q) \le 1,\qquad |T_q - T_0|,\; |v_q|,\; |S_q - S_0| \le 15q, \nonumber \\
 &\partial_u v_q \le 2q \text{ (one-sided)},\qquad c|S_q'| \le 1, \label{eq:T-bounds} \\
 &0 \le \ell_i \le 1, \qquad k_i(1 - \ell_i) \le \tfrac{1}{2}\alpha q^3, \qquad k_i|\partial_{u_i}\ell_i| \le \alpha q . \label{eq:ell-bounds}
\end{align}
For~\eqref{eq:T-bounds}, \(|\sqrt{\cos^2 v + q^2} - |\cos v|| \le q\) and \(0 \le \partial_q\sqrt{\cos^2 v + q^2} \le 1\) yield \(1 - 2q \le c(q) \le 1\) and \(|\partial_q T_q| \le 4\pi < 15\) on one period (and on every lift by \(T_q(t+2\pi)=T_q(t)+4\)), giving \(|T_q - T_0|, |v_q|, |S_q - S_0| \le 15q\). Differentiating gives \(\partial_u v_q = -q(c'/c + q/(\cos^2 t + q^2)) \le -q c'/c \le 2q\) (one-sided) and \(c|S_q'(u)| = |\cos t|/\sqrt{\cos^2 t + q^2} \le 1\).

For~\eqref{eq:ell-bounds}, note \(X_0^2 \le |Z - e_i|^2\) (since \(e_i = \pm\ii\)) and \(R_2 - q^2 = (1 - q^2)X_0^4 \ge 0\). Hence \(0 \le \ell_i \le 1\) and
\[
 1 - \ell_i = \frac{R_2 - q^2}{\sqrt{\cos^2\theta_i + R_2}\big(\sqrt{\cos^2\theta_i + R_2} + \sqrt{\cos^2\theta_i + q^2}\big)}
 \le \frac{(1 - q^2)X_0^4}{R_2}.
\]
For \(X_0=0\) the left side below vanishes. Otherwise use \(k_i \le \alpha q^4 / X_0^2\) and 2-term AM--GM \(R_2 = q^2 + (1-q^2)X_0^4 \ge 2 q \sqrt{1-q^2}\,X_0^2\),
\[
 k_i(1 - \ell_i) \le \alpha q^4\frac{(1 - q^2)X_0^2}{q^2 + (1 - q^2)X_0^4} \le \frac{\alpha q^3}{2}\sqrt{1-q^2} \le \frac{\alpha q^3}{2} .
\]
Similarly, exact differentiation in \(\theta_i\) divided by \(T_q'(\theta_i) = c(q)\sqrt{\cos^2\theta_i + q^2}\) gives
\[
 |\partial_{u_i}\ell_i| = \frac{|\cos\theta_i\sin\theta_i|\,(R_2 - q^2)}{c(q)(\cos^2\theta_i + q^2)(\cos^2\theta_i + R_2)^{3/2}}
 \le \frac{(1 - q^2)X_0^4}{2 c(q)\,q\,R_2^{3/2}},
\]
using \(|\cos\theta_i|/(\cos^2\theta_i + q^2) \le 1/(2q)\). Setting \(t = \sqrt{1 - q^2}\,X_0^2 \ge 0\), maximizing \(t/(q^2 + t^2)^{3/2}\) at \(t^2 = q^2/2\) gives \(\frac{2}{3\sqrt{3}} q^{-2}\), and since \(c(q) \ge 1 - 2a > 0.99\),
\[
 k_i|\partial_{u_i}\ell_i| \le \frac{\alpha q^3}{2 c(q)}\cdot\frac{t}{(q^2 + t^2)^{3/2}}
 \le \frac{\alpha q}{3\sqrt{3}\,c(q)} < \alpha q .
\]

\begin{proofof}{Lemma~\ref{lem:cont-gain}}
By~\eqref{eq:T-bounds}--\eqref{eq:ell-bounds}, the coordinate differences of two lifts obey upper differential inequalities with diagonal rate at most \(2q + \alpha q = O(q)\), off-diagonal coupling \(k_i\) (as \(c|S_q'| \le 1\), \(\ell_i \le 1\)), and the additive error difference. Removing the diagonal rate via an integrating factor costs \(e^{C q_j}\). Keeping only the active off-diagonal entry yields a nilpotent rank-\(1\) comparison matrix whose transition norm on any subinterval of \([j, j+1]\) is at most \(1 + K_j + q_j^2\). Variation of constants and Gronwall's inequality for the passive entry then produce the factor
\[
 e^{C q_j}(1 + K_j + q_j^2)\exp\big((1 + K_j + q_j^2)(\alpha q_j^4 + q_j^2)\big).
\]
By~\eqref{eq:massbound}, \(1/K_j = O(q_j)\) and \(K_j(\alpha q_j^4 + q_j^2) = O(q_j)\), giving \(K_j(1 + C q_j)\). \qed
\end{proofof}

\subsection{Proof of Lemma~\ref{lem:cont-branches} (Crossing Multiplication)}\label{app:cont-branches}

\begin{proofof}{Lemma~\ref{lem:cont-branches}}
Start with one turn of \(u_1\) from \(1\) to \(5\). Inductively maintain disjoint-interior parameter arcs on which the source spans \([1 + 4l, 5 + 4l]\) (staying within it) and the other coordinate has lifted range \(\le 5\). On stage \(j\), \eqref{eq:T-bounds} and the passive mass bound~\eqref{eq:massbound} imply the source moves by at most \(15 q_j + \alpha q_j^4 \le 16 q_j\). Integrating~\eqref{eq:u-ode} for the active coordinate \(i\) yields
\[
 u_i^{\mathrm{end}} = u_i^{\mathrm{start}} + K_j S_0(u_{3-i}^{\mathrm{start}}) + \eta, \qquad
 |\eta| \le 34 K_j q_j + 16 q_j,
\]
since source drift (\(\le 16 q_j\)), \(|S_q - S_0| \le 15 q_j\), and \(1 - c \le 2 q_j\) cost \(\le 33 q_j\) per unit active mass, while \(\int (|v_q| + k_i(1-\ell_i)) \le 15 q_j + \frac{1}{2}\alpha q_j^3 < 16 q_j\). Split the input arc at a point where \(u_{3-i}^{\mathrm{start}} = 3 + 4l\); across each half-arc \(S_0\) varies by \(2\), so the endpoints of \(u_i^{\mathrm{end}}\) differ by at least \(D = 2 K_j - 5 - 68 K_j q_j - 32 q_j\). Any continuous function with endpoint difference \(D\) crosses at least \(D/4 - 2\) complete intervals \([1+4l', 5+4l']\), and successive first-hit/last-exit subarcs have disjoint interiors while keeping the new passive coordinate within range \(4 + 32 q_j < 5\). Summing both half-arcs gives at least \(K_j - 34 K_j q_j - 16 q_j - 6.5 \ge K_j(1 - 10^4 q_j)\) child arcs per parent arc (using \(K_j \ge 1/(1200\,q_j)\)). Iteration gives \(\ge c_b P_m\) intervals. \qed
\end{proofof}

\subsection{Proof of Lemma~\ref{lem:cont-box} (Degree, Product-Rule Lipschitz, and Faces)}\label{app:cont-box}

\begin{proofof}{Lemma~\ref{lem:cont-box}}
Exact degree bookkeeping after canceling \(d_i, b_i\) gives \(\deg q = 2\), \(\deg R_2 = 8\), \(\deg d_i = 20\), \(\deg \Pi = 48\), \(\deg S = 49\), \(\deg v = 51\), \(\deg \omega_0 = 50\), \(\deg \omega_i = 38\), and \(\deg(R_0/b_i) = 57\), so \(\deg f_{m,\alpha} = 57\) (the first term of \(R_0/b_1\) contains a nonzero \(p^{50}X_0^4b_1b_2^2\) term, absent from the other summands).

On \(X = [-3, 2] \times \{|z|\le 2\}^3 \times [-8, 8]^2\) with \(H_m \in [0.99, 1]\) (\(m \ge 4\)) and \(\alpha \in [1, 64]\), we have \(|h| \le 3\), \(|q| \le 8a\), \(|q_h| \le 6a\), \(R_2 \le 16.01\), \(d_i \le 10\), and \(|b_i| \le 8\). For the small corrections, use a pair \((V,D)\) bounding the absolute value and every absolute first partial, respectively. Pairs add componentwise and multiply by \((V,D)(W,E)=(VW,VE+WD)\). Use \((3,1)\) for \(h\), \((8,6)\) for \(1-h^2\), \((10,7)\) for \(d_i\), \((2,1)\) for each carrier coordinate and \((8,1)\) for \(b_i\). For \(d_i\), the derivatives in carrier coordinates have magnitude at most \(6\) and the clock derivative is at most \(10(8a)^9(6a)\). Cancel all divisor factors before multiplying. This gives the following upper bounds on \(D\), with rational arithmetic detailed in \texttt{scripts/verify\_all\_math.py}:
\[
\begin{array}{c|cccc}
 &\dot p &(\omega_0Jz_0)_j &(\omega_i Jz_i)_j\ (i=1,2)&(-X_i\omega_iY_i+R_0)/b_i\\ \hline
D &1.3\cdot10^{-10}&2.2\cdot10^{-26}&7.4\cdot10^{-63}&5.8\cdot10^{-26}.
\end{array}
\]
 The Jacobian of \(f_{m,\alpha}\) on \(X\) is therefore dominated by the low-degree terms: each \((1 - |z_i|^2)z_i\) has Jacobian Frobenius norm \(\le 16\) on \(|z_i| \le 2\), and each \(-b_i E_i = -b_i(b_i^2 - X_i^2 - R_2)\) has gradient entries bounded by \(|3 b_i^2 - X_i^2 - R_2| \le 213\) (w.r.t.\ \(b_i\)), \(|2 b_i X_i| \le 32\) (w.r.t.\ \(X_i\)), \(|4 b_i(1-q^2)X_0^3| \le 256\) (w.r.t.\ \(X_0\)), and \(< 10^{-15}\) (w.r.t.\ \(p\)), giving row norm \(\le 335\). Thus the total Frobenius norm on \(X\) is at most \(\sqrt{3\cdot16^2+2\cdot335^2}+9\cdot10^{-9}<475 < 10^3\), and convexity of \(X\) yields \(\Lip_X f_{m,\alpha} \le 10^3\).

On the boundary faces of \(X\): at \(|z_i| = 2\), radial velocity is \(-6 < 0\); at \(|b_i| = 8\), \(E_i \ge 64 - 4 - 16.01 > 43\) while the \(\nu\)-scaled fraction in \(\dot{b}_i\) has magnitude \(< 10^{-9}\), forcing \(\dot{b}_i\) strictly inward. At \(p = -3\) (\(h \in [-3, -2.97]\)), both \(1-h^2 < 0\) and \(h+2 < 0\), so \((1-h^2)(h+2) > 7.5 > 0\); at \(p = 2\) (\(h \in [1.98, 2]\)), \(1-h^2 < 0\) and \(h+2 > 0\), so \((1-h^2)(h+2) < -11 < 0\). At both \(p\)-faces, \(q^2 > 8 a^2 > 0\) implies \(R_2 \ge q^2 > 0\) and \(d_i \ge q^{10} > 0\), so \(\Pi = 0\) forces some \(b_i = 0\) and hence \(E_i \le -q^2 < 0\); thus \(\Pi + E_1^2 + E_2^2 > 0\) uniformly over the compact faces and parameter box. Strict inward margins persist under a common radius \(\eps_0 > 0\), proving robust invariance of \(X\) by the first-exit argument. \qed
\end{proofof}

\subsection{Proofs of Lemma~\ref{lem:cont-physical} and Proposition~\ref{prop:cont-safe}}\label{app:cont-physical}

\begin{proofof}{Lemma~\ref{lem:cont-physical}}
On the strip \(|h| \le H_m\), we have \(q_m \le q \le a\), \(1 - h^2 = q/a \ge q\), and \(h + 2 \ge 1\). Throughout \(X\) in this strip, if both \(|b_i| \ge q/2\) then \(d_i \ge q^{10}\) and \(\Pi \ge q^{26}/16\), giving \(v \ge c q^{27}\); otherwise some \(|b_i| < q/2\), whence \(E_i \le -3 q^2/4\) and \(\dot{h}_{\mathrm{nom}} \ge c q^5 \ge c q^{27}\). Since \(\eps \le 1/P_m \ll q_m^{27}\), \(h\) increases strictly across the strip until \(p = 1\), and the strictly positive velocity on \(p = 1\) prevents any return (and likewise prevents downward exit at \(p = -1\)).

Starting from \(|z_i| = 1\), the restoring drift \((1 - |z_i|^2)|z_i|\) dominates radius-\(\eps\) disturbances, keeping \(||z_i| - 1| \le 2\eps\). Differentiating \(E_i = b_i^2 - X_i^2 - R_2\) along the perturbed flow cancels the nominal angular terms identically:
\[
 \dot{E}_i = -2 b_i^2 E_i - 2(1 - |z_i|^2)X_i^2 - 2q(1 - X_0^4)q_h(\dot{h}-v) - 4(1-q^2)X_0^4(1-|z_0|^2) + O(\eps),
\]
so \(|\dot{E}_i + 2 b_i^2 E_i| \le C_1(\eps + \max_\ell E_\ell^2)\). While \(\max_\ell |E_\ell| \le C_0 \eps q^{-2}\), super-exponential growth of \(P_m\) gives \(\max_\ell E_\ell^2 \le \eps\) and \(\max_\ell |E_\ell| \le q^2/4\), whence \(b_i^2 \ge 3 q^2/4\). Moreover, since \(\Pi \le 10^6 q^2\) and \(\nu = 10^{-16}\),
\[
 \frac{|\dot{q}|}{q} \le 6\nu\Big(\Pi + \sum_{\ell=1}^2 E_\ell^2\Big) + \frac{2\eps}{1 - h^2} \le \frac{q^2}{8}
\]
for large \(m\). On a moving tube face \(|E_i| = C_0 \eps q^{-2}\), the outward derivative of \(|E_i|\) is at most \(-3 C_0 \eps/2 + 2 C_1 \eps\), while the boundary shrinks at speed at most \(2 C_0 \eps q^{-2}(|\dot{q}|/q) \le C_0 \eps/4\). Picking \(C_0 > 4 C_1 + 1\) gives strict inwardness, proving \(|E_i| \le C_0 \eps q^{-2}\) and \(b_i \ge q/2\) throughout the strip.

Inside this tube, \(v \ge c q^{27}\), \(|\dot{h} - v| \le C\eps\), and \(\dot{h} \ge v/2\), so the angular error per unit \(|\dd h|\) from \(\dot{h} - v\) and angular noise is \(\le C\eps q^{-54}\). Replacing data by unit phases and \(b_i\) by \(\sqrt{\cos^2\theta_i + R_2}\) incurs errors \(O(\eps)\) in \(Y_i, d_i, R_2\), \(O(\eps q^{-3})\) in \(b_i\), \(O(\eps q^{-5})\) in \(1/b_i\), and \(O(\eps q^{-20})\) in \(1/d_i\). With \(|\dd s/\dd h| \le 2/q\), the ideal ratios \(\omega_i/v\) agree with~\eqref{eq:aux-ode} up to \(C\eps q^{-56}\) per unit \(|\dd h|\). Integrating outward from \(h = 0\) with \(\beta = \psi|_{h=0}\) gives \(\dist_{\R/(2\pi\Z)}(\psi, \beta + \pi s) \le C\eps q(s)^{-56}\); initial \(z_0 = 1\) at \(s = m\) (even \(m\)) gives \(\dist(\beta, 0) \le C\eps q_m^{-56}\). Finally, the \(\psi\)-derivative of the right side of~\eqref{eq:aux-ode} is bounded by \(C q^{-22}\), so replacing \(\psi\) by \(\beta + \pi s\) adds \(\le C\eps q^{-78}\) per unit \(|\dd s|\). Passing to \(u_i = T_q(\theta_i)\) multiplies errors by \(T_q' \le 2\) (integrating in \(h\) first near \(h = 0\) avoids the integrable endpoint singularity in \(|h| = \sqrt{1 - e^{-s}}\)), yielding stage-\(j\) integrated error \(\le C\eps q_{j+1}^{-80}\). Since \(|\partial_\psi k_i| \le C q^{-16}\), shifted stage masses deviate by \(\le C\eps q_m^{-72} \le q_m^2\). \qed
\end{proofof}

\begin{proofof}{Proposition~\ref{prop:cont-safe}}
For any putative radius-\(\eps\) visit to \(U\), Lemma~\ref{lem:cont-physical} splits the path at \(h = 0\) into two outward arms on \([0, m]\) sharing midpoint angles and shifted phase \(\beta + \pi s\). Choosing coincident midpoint lifts and propagating stage errors via Lemma~\ref{lem:cont-gain} bounds the endpoint lift difference at \(s = m\) by
\[
 C\eps P_m \prod_{j \ge 0}(1 + C q_j) \sum_{j \ge 0} \frac{q_{j+1}^{-80}}{\prod_{\ell < j}(1/(1200\,q_\ell))}
 \;\le\; C_* \eps P_m ,
\]
where the product converges and the denominator grows as \(\exp(j^2/2 + O(j))\) against numerator \(\exp(80j + O(1))\), making \(C_*\) finite and independent of \(m, \alpha\). At \(I\) we have \(z_1 = 1\) (\(u_1 \equiv 0 \pmod{4}\)), whereas at \(U\) we have \(z_1 = -1\) (\(u_1 \equiv 2 \pmod{4}\)). Taking \(c_s = \min(1, 1/(1 + C_*))\) makes the endpoint difference \(< 1\), a contradiction. \qed
\end{proofof}

\section{Full Proofs for Section~\ref{sec:quadratic} (Quadratic Realizations)}\label{app:quad}

\subsection{Proof of Theorem~\ref{thm:disc-quad} (Parallel Cyclic Circuit Layering)}\label{app:disc-quad}

\begin{proofof}{Theorem~\ref{thm:disc-quad}}
Factor the polynomial map \(F(a)\) of Section~\ref{sec:disc-map} (\(a \in [0, 1/16]\)) into \(K = 49\) parallel quadratic layers \(F(a) = G_{K,a} \circ \cdots \circ G_{1,a}\) (\(G_{i,a} : \R^{s_{i-1}} \to \R^{s_i}\), \(s_0 = s_K = 7\), \(\deg G_{i,a} \le 2\)), where each layer applies degree-\(2\) polynomials simultaneously to active registers:
\begin{itemize}
\item Each cubic iteration \(b_{\ell+1} = \frac{1}{2}(3 - |b_\ell|^2)b_\ell\) uses \(2\) layers (computing \(|b_\ell|^2\) in the first, multiplying by \(b_\ell\) in the second), so 7 steps of \(\NN\) use \(14\) layers.
\item Shear~1 (\(\mathcal{H}\)): Layer~1 computes \(D(y)\), \(|z|^2\), and launches the clock \((2u, v/2)\) and latch \(\mu(u-v/2)\) in parallel; Layers~2--15 evaluate \(\NN(D(y))\), \(c^+\), \(\mu^+\), and \(z P(|z|^2)\) concurrently; Layer~16 forms \(z_1 = (z P(|z|^2))\,\NN(D(y))\).
\item Shear~2 (\(\mathcal{V}\)): Layer~17 forms \(D(z_1), |y|^2\); Layers~18--31 evaluate \(\NN(D(z_1))\) and \(y P(|y|^2)\); Layer~32 squares \(\NN(D(z_1))^2\); Layer~33 forms \(y_1\).
\item Shear~3 (\(\mathcal{H}\)): Layer~34 forms \(D(y_1), |z_1|^2\); Layers~35--48 evaluate \(\NN(D(y_1))\) and \(z_1 P(|z_1|^2)\); Layer~49 outputs \((c^+, z_2, y_1, \mu^+)\).
\end{itemize}
Here is an explicit count including pass-through registers. Start each radial calculation with \(t=|z|^2-1\) (or \(t=|y|^2-1\)). On the next three layers retain \(t,t^2\), then \(P=1+t/4-2t\,t^2\), then the two coordinates of \(zP\) or \(yP\). Each two-dimensional normalizer alternates between three registers (the pair and its squared norm) and two (the updated pair). A scalar normalizer uses two and one. Affine operations, including division by two at initialization, can be absorbed into a layer. In the first shear carry the pair \((u,v)\) and the unchanged data \(y\), and evaluate the clock and latch normalizers alongside the data normalizer. At layer 16 store the two coordinates of \(c^+\) and the latch. The second shear carries those three, \((u,v)\), and \(z_1\). The third needs only the three and \(y_1\) once \(D(y_1)\) has been formed. In order \(i=0,\ldots,48\), the following widths suffice (a superscript \(\times6\) repeats a pair six times):
\[
\begin{aligned}
0\text{--}16 &: 7,12,16,12,(14,11)^{\times6},9,\\
17\text{--}33 &: 12,14,12,(12,11)^{\times6},11,9,\\
34\text{--}48 &: 10,12,10,(10,9)^{\times6}.
\end{aligned}
\]
The sum is \(548\). Output layer 49 returns to block 0, which is already counted. All coefficients are continuous in \(a\in[0,1/16]\).

Fix \(x_* = ((0, 1), 1, 1, 1) \in I\), put \(b_{0,a} = b_{K,a} = 0\) and \(b_{i,a} = G_{i,a}\circ\cdots\circ G_{1,a}(x_*)\) (\(1 \le i < K\)), and translate each layer to \(g_{i,a}(v) = G_{i,a}(v + b_{i-1,a}) - b_{i,a}\). Then \(\deg g_{i,a} \le 2\), \(g_{K,a}\circ\cdots\circ g_{1,a} = F(a)\), and \(0 \in \R^{s_i}\) for \(1\le i<K\) represents the exact partial evaluation of \(x_*\). On \(\prod_{i=0}^{K-1}\R^{s_i}\), define the autonomous quadratic map
\[
 E_a(v_0, \dots, v_{K-1}) = \big(g_{K,a}(v_{K-1}),\; g_{1,a}(v_0),\; \dots,\; g_{K-1,a}(v_{K-2})\big).
\]
Set \(Y_0 = X\). For dyadic \(h = 2^{-j} > 0\), recursively let \(Y_i\) (\(1 \le i < K\)) be the finite union of closed grid cubes of side \(h\) meeting \(g_{i,0}(Y_{i-1}) + h\B\). Since each step adds Hausdorff distance at most \(h(1 + \sqrt{s_i})\), uniform continuity implies \(Y_i\) approaches \(g_{i,0}\circ\cdots\circ g_{1,0}(X)\) as \(h \downarrow 0\). Because \(F(0)(X)\) lies a positive distance inside \(X\) by Lemma~\ref{lem:disc-real}, fix the first \(h = 2^{-j}\) with \(g_{K,0}(Y_{K-1}) + 2h\B \subset X\). By uniform continuity in \(a\), for all sufficiently small \(a \ge 0\), every layer maps \(Y_{i-1}\) with output error \(\le h/2\) into \(Y_i\) cyclically, making \(Y = \prod_{i=0}^{K-1} Y_i\) a fixed compact semialgebraic robust domain with \(0 \in Y_i\) (\(i > 0\)).

Set \(I_{\mathrm{q}} = I \times \{0\}^{K-1}\) and \(U_{\mathrm{q}} = U \times \prod_{i=1}^{K-1} Y_i\). Let \(L_g\ge1\) bound the layer Lipschitz constants on the convex hulls of their compact input domains, uniformly over the compact parameter interval and put \(C_g = \sum_{j=0}^{K-1} L_g^j\). Propagating microstep noise of norm \(\le \eps\) through \(K\) layers produces a block-\(0\) error \(\le C_g\eps\) per complete circuit evaluation. For any residue class starting from a nonzero block \(i > 0\), its initial \(0\) is the exact intermediate state of \(x_* \in I\), so its first visit to block \(0\) equals a perturbed \(F_N\)-evaluation from \(x_*\) with zero noise on the omitted prefix. Thus every residue class modulo \(K\) at block \(0\) follows a radius-\((C_g\eps)\) orbit of \(F_N\) from \(I\), guaranteeing safety whenever \(\eps \le h/2\) and \(C_g\eps \le c_*\lambda^{-N}\).

At time \(KN\), the nonzero blocks of a nominal trajectory from \(I_{\mathrm{q}}\) depend only on their fixed initial zeros. Freezing them at those values and placing \(\gamma(t)\) of Section~\ref{sec:disc-lower} in block \(0\) embeds a Euclidean circle with \(2q_N\) alternating reachable and backward-unsafe points, forcing degree \(\ge q_N\) at \(r = 0\). Taking \(N = \lfloor\log_\lambda(c_*/(C_g\eps))\rfloor\) proves the lower bound, and Proposition~\ref{prop:disc-upper} gives the matching upper bound. \qed
\end{proofof}

\subsection{Proof of Theorem~\ref{thm:cont-quad} (Stabilized Monomial Lifting)}\label{app:cont-quad}

\begin{proofof}{Theorem~\ref{thm:cont-quad}}
Let \(\Mset \subset \Z_{\ge 0}^9 \setminus \{0\}\) be the following fixed divisor-closed support cover for~\eqref{eq:cont-field}. After symbolic cancellation of the denominators, bound the support of each sum by a union and that of each product by the set of pairwise exponent sums. At each operation retain only componentwise maximal exponents, which preserves the final downward closure. Treat each nonzero scalar coefficient as a constant and take divisors of the resulting maximal monomials, discarding the constant. This gives \(|\Mset|=14{,}682\) and maximum degree \(d=57\); the finite enumeration is reproduced in \texttt{scripts/verify\_all\_math.py}. Cancellations may shrink the actual support. The cover works for every \(m,\alpha\). Introduce a coordinate \(y_\beta\) for each \(\beta \in \Mset\), identifying \(y_{\mathbf{e}_i} = x_i\) and \(y_0 \equiv 1\), and write \(F_i(y)\) for the affine lift of \(f_i(x)\). Because \(\Mset\) is divisor-closed, \(\beta - \mathbf{e}_i \in \Mset \cup \{0\}\) whenever \(\beta_i > 0\). For each \(\beta \in \Mset\) with \(|\beta| \ge 2\), choose the smallest index \(j\) with \(\beta_j > 0\), and set
\begin{align*}
 \dot{x}_i &= F_i(y), \\
 \dot{y}_\beta &= \sum_{i : \beta_i > 0} \beta_i y_{\beta - \mathbf{e}_i} F_i(y) - \big(y_\beta - x_j y_{\beta - \mathbf{e}_j}\big).
\end{align*}
This field is quadratic, and by the product rule the monomial graph \(\{y_\beta = x^\beta\}\) is nominally invariant. Setting \(E_\beta = y_\beta - x^\beta\) (\(E_\beta \equiv 0\) for \(|\beta| \le 1\)), under radius-\(\eps\) disturbances in all coordinates, direct differentiation while \(x \in X\) gives
\begin{align*}
 \dot{E}_\beta &= -E_\beta + x_j E_{\beta - \mathbf{e}_j}
 + \sum_{i : \beta_i > 0} \beta_i E_{\beta - \mathbf{e}_i} F_i(y) + \xi_\beta, \\
 |\xi_\beta| &\le Q\eps, \qquad Q = 1 + d\cdot 8^{d-1},
\end{align*}
where \(\xi_\beta\) combines the disturbance on \(y_\beta\) and the base disturbances in \(\frac{\dd}{\dd t}(x^\beta)\).

On \(\{x \in X,\; \max_\beta |E_\beta| \le 1\}\), fix uniform bounds \(M_1\) on \(\max_i |F_i(y)|\) and \(C_1 \ge 1\) satisfying \(\|F(y) - f(x)\|_2 \le C_1\max_\beta |E_\beta|\) over the compact parameter family of Lemma~\ref{lem:cont-box}. Put \(R_1 = 2(1 + 8 + d M_1)\), pick \(\delta_1 \in (0, 1]\) so \(C_1 \delta_1\) is less than half the common strict inward normal-velocity margin on the faces of \(X\) from Lemma~\ref{lem:cont-box}, set \(t_k = \delta_1 R_1^{k - d}\), and define the fixed compact semialgebraic domain
\[
 X' = \big\{\, x \in X,\; |E_\beta| \le t_{|\beta|} \;\; (\beta \in \Mset,\; |\beta| \ge 2) \,\big\}.
\]
At any base face of \(X\), the projected field retains at least half its strict inward margin; on an error face \(|E_\beta| = t_k\) (\(k = |\beta| \ge 2\)), the outward derivative is at most \(-t_k + (8 + d M_1) t_{k-1} + Q\eps < 0\) for sufficiently small \(\eps\). The first-exit argument proves robust invariance of \(X'\) at a common positive radius, and compactness gives a uniform Lipschitz bound.

Let \(I', U'\) be the graphs of \(y_\beta = x^\beta\) over \(I, U\). From \(I'\) (\(E_\beta(0) = 0\)), variation of constants along the hierarchical error equations gives \(\max_{|\beta|=k} |E_\beta(t)| \le C'_k \eps\) for all \(t \ge 0\), where \(C'_1 = 0\) and \(C'_k = Q + (8 + d M_1) C'_{k-1}\). Hence the projected trajectory \(x(t)\) satisfies \(\dot{x} = f(x) + \tilde{w}\) with \(\|\tilde{w}\|_2 \le C_g\eps\), \(C_g = 1 + C_1\max_k C'_k\). Choosing the nine-dimensional hard instance of Section~\ref{sec:continuous} for radius \(C_g\eps\) ensures safety of the quadratic system at radius \(\eps\). Restricting any radius-\(0\) semantic barrier \(B(y)\) of degree \(b\) to the nominal invariant graph produces a radius-\(0\) semantic barrier for \(f\) of degree at most \(d b = 57 b\), forcing \(b \ge c_b c_s/(4 d C_g\eps) = \Omega(\eps^{-1})\). Proposition~\ref{prop:cont-upper} gives the matching upper bound. \qed
\end{proofof}

\section{Full Self-Contained Proof of Theorem~\ref{thm:sos} (Putinar SOS Bounds)}\label{app:sos}

We establish two self-contained Positivstellensatz tools---an effective Putinar certificate on the Euclidean ball via spherical convolution (Lemma~\ref{lem:ball-putinar}) and an analytic \L{}ojasiewicz lifting from an arbitrary Archimedean basic semialgebraic set to its bounding ball (Lemma~\ref{lem:loj-lift})---and combine them with truncated Jackson barriers on the Archimedean ellipsoid \(\mathcal{E}\) to prove Theorem~\ref{thm:sos}.

\subsection{Effective Putinar Certificate on the Euclidean Ball}\label{app:ball-putinar}

\begin{lemma}[Spherical-Convolution Putinar Bound on \(\B^m\)]\label{lem:ball-putinar}
Let \(P \in \R[x_1, \dots, x_m]\) (\(m \ge 1\)) have total degree at most \(D \ge 1\), and suppose \(0 < \eta \le P(x) \le M\) for all \(x \in \B^m = \{x \in \R^m : \|x\|_2 \le 1\}\). Then for every integer \(r \ge \lceil \pi^2 m D^2 M / \eta \rceil\), there exist sum-of-squares polynomials \(\sigma_0, \sigma_1\) with \(\deg \sigma_0 \le 2r\) and \(\deg \sigma_1 \le 2r - 2\) such that
\[
 P(x) \;=\; \sigma_0(x) + \sigma_1(x)\,\big(1 - \|x\|_2^2\big).
\]
\end{lemma}

\begin{proof}
Lift \(P\) to the unit sphere \(\mathbb{S}^m = \{u = (x, y) \in \R^{m+1} : \|x\|_2^2 + y^2 = 1\}\) by setting \(P(x, y) := P(x)\); clearly \(\eta \le P(u) \le M\) on \(\mathbb{S}^m\). For integer \(r \ge 1\), define the rotation-invariant spherical convolution operator on \(L^2(\mathbb{S}^m)\) by
\[
 (T_r F)(u) = \frac{1}{c_r}\int_{\mathbb{S}^m} (1 + u \cdot v)^r\,F(v)\,\dd\sigma(v),
 \qquad c_r = \int_{\mathbb{S}^m} (1 + u \cdot v)^r\,\dd\sigma(v) > 0 .
\]
For \(m \ge 2\), the Funk--Hecke formula shows that every spherical harmonic subspace \(\mathcal{H}_\ell(\mathbb{S}^m)\) is an eigenspace of \(T_r\); for \(m = 1\), evenness of \((1 + \cos\theta)^r\) gives \(\int_{-\pi}^{\pi} (1+\cos\theta)^r\sin(\ell\theta)\,\dd\theta = 0\), so \(\mathcal{H}_\ell(\mathbb{S}^1) = \operatorname{span}\{\cos(\ell\theta), \sin(\ell\theta)\}\) is likewise an eigenspace of \(T_r\). Since \(\mathrm{Pol}_{\le D}(\mathbb{S}^m) = \bigoplus_{\ell=0}^D \mathcal{H}_\ell(\mathbb{S}^m)\), \(T_r\) maps the finite-dimensional Banach space \((\mathrm{Pol}_{\le D}(\mathbb{S}^m), \|\cdot\|_{\infty,\mathbb{S}^m})\) into itself.

Fix \(F \in \mathrm{Pol}_{\le D}(\mathbb{S}^m)\) and \(u \in \mathbb{S}^m\). Parametrize \(\mathbb{S}^m \setminus \{\pm u\}\) by \(v = (\cos\theta)u + (\sin\theta)w\) with \(\theta \in (0, \pi)\) and \(w \in \mathbb{S}^m \cap u^\perp\) (the two-point counting space \(\{\pm w_0\}\) when \(m = 1\)), where surface measure splits as \(\dd\sigma(v) = \sin^{m-1}\theta\,\dd\theta\,\dd\sigma_u(w)\) and is invariant under \(w \mapsto -w\). For each fixed \(w\), \(g(\theta) = F((\cos\theta)u + (\sin\theta)w)\) is a univariate trigonometric polynomial of degree \(\le D\) with \(\|g\|_\infty \le \|F\|_{\infty,\mathbb{S}^m}\), so Bernstein's inequality applied twice gives \(\|g''\|_\infty \le D^2 \|F\|_{\infty,\mathbb{S}^m}\). By Taylor's theorem and \(\theta^2 \le \frac{\pi^2}{2}(1 - \cos\theta)\) on \([0, \pi]\),
\[
 \Big|\frac{g(\theta) + g(-\theta)}{2} - g(0)\Big|
 \le \frac{\theta^2}{2}\|g''\|_\infty
 \le \frac{\pi^2 D^2}{4}(1 - \cos\theta)\|F\|_{\infty,\mathbb{S}^m}.
\]
Averaging over \(w\) and substituting \(t = \cos\theta\) yields
\[
 |(T_r F)(u) - F(u)|
 \le \frac{\pi^2 D^2}{4}\|F\|_{\infty,\mathbb{S}^m} \cdot \frac{\int_{-1}^{1}(1+t)^r(1-t)(1-t^2)^{(m-2)/2}\,\dd t}{\int_{-1}^{1}(1+t)^r(1-t^2)^{(m-2)/2}\,\dd t}.
\]
Both integrals converge for all \(m \ge 1, r \ge 1\); evaluating them via \(\int_{-1}^{1}(1+t)^A(1-t)^B\,\dd t = 2^{A+B+1}\Gamma(A+1)\Gamma(B+1)/\Gamma(A+B+2)\) with \(A = r + (m-2)/2\) and \(B = (m-2)/2\) versus \(B' = m/2\) gives the exact ratio \(m/(r+m)\). Thus \(\|(\Id - T_r)F\|_{\infty,\mathbb{S}^m} \le \rho_r \|F\|_{\infty,\mathbb{S}^m}\) with \(\rho_r = \frac{\pi^2 m D^2}{4(r+m)}\).

For \(r \ge \lceil \pi^2 m D^2 M/\eta \rceil\) (note \(r \ge 10\) since \(M \ge \eta\)), \(\rho_r < \eta/(4M) \le 1/4\), so the Neumann series \(Q := \sum_{k=0}^\infty (\Id - T_r)^k P \in \mathrm{Pol}_{\le D}(\mathbb{S}^m)\) converges and satisfies \(T_r Q = P\) with
\[
 \|Q - P\|_{\infty,\mathbb{S}^m} \le \frac{\rho_r}{1 - \rho_r} M < \frac{4}{3}\cdot\frac{\eta}{4} = \frac{\eta}{3},
\]
whence \(Q(v) \ge 2\eta/3 > 0\) on \(\mathbb{S}^m\). For all \(u, v \in \mathbb{S}^m\), \(\|u\|_2^2 = \|v\|_2^2 = 1\) gives the pointwise identity \(1 + u\cdot v = \frac{1}{2}\sum_{i=1}^{m+1}(u_i + v_i)^2\), and raising to the \(r\)-th power via the multinomial theorem gives
\[
 (1 + u\cdot v)^r = \frac{1}{2^r}\sum_{|\alpha|=r}\frac{r!}{\alpha!}\Big(\prod_{i=1}^{m+1}(u_i + v_i)^{\alpha_i}\Big)^2 \qquad (u, v \in \mathbb{S}^m).
\]
Writing \(\prod_{i=1}^{m+1}(u_i+v_i)^{\alpha_i} = c_{v,\alpha}^\top \mathbf{m}_r(u)\) in the vector \(\mathbf{m}_r(u)\) of monomials of degree \(\le r\) in \(u = (x, y)\), we obtain the pointwise equality \(P(x) = (T_r Q)(u) = \mathbf{m}_r(u)^\top G \mathbf{m}_r(u)\) on \(\mathbb{S}^m\), where \(G = (2^r c_r)^{-1}\int_{\mathbb{S}^m} Q(v)\sum_{|\alpha|=r}\frac{r!}{\alpha!}c_{v,\alpha}c_{v,\alpha}^\top\,\dd\sigma(v)\) is finite, symmetric, and positive semidefinite. Spectral decomposition of \(G\) gives finitely many polynomials \(h_k(x, y)\) of total degree \(\le r\) with \(P(x) = \sum_k h_k(x, y)^2\) pointwise on \(\mathbb{S}^m\). Separating even and odd powers of \(y\) and substituting \(y^2 = 1 - \|x\|_2^2\) produces polynomials \(a_k, b_k \in \R[x]\) with \(\deg a_k \le r\), \(\deg b_k \le r - 1\), and \(h_k(x, y) = a_k(x) + y b_k(x)\) pointwise on \(\mathbb{S}^m\), so
\[
 P(x) = \sum_k a_k(x)^2 + \big(1 - \|x\|_2^2\big)\sum_k b_k(x)^2 + 2y\sum_k a_k(x) b_k(x) \qquad ((x, y) \in \mathbb{S}^m).
\]
For every \(x \in \B^m\), averaging the evaluations at \((x, +\sqrt{1-\|x\|_2^2})\) and \((x, -\sqrt{1-\|x\|_2^2})\) cancels the \(y\)-term and yields \(P(x) = \sigma_0(x) + \sigma_1(x)(1 - \|x\|_2^2)\) on \(\B^m\), hence identically in \(\R[x]\) since \(\B^m\) has nonempty interior. \qed
\end{proof}

\subsection{Analytic \L{}ojasiewicz Lifting to the Bounding Ball}\label{app:loj-lift}

\begin{lemma}[Analytic \L{}ojasiewicz Lifting]\label{lem:loj-lift}
Let \(S = S(g) \subset \R^n\) be nonempty with \(g = (g_1,\dots,g_q)\), \(R^2 - \|x\|_2^2 \in \QM_{r_0}(g)\) (\(R > 0\), \(r_0 \ge 2\)), \(|g_j(x)| \le 1\) on \(B_R = \{\|x\|_2 \le R\}\), \(d_g = \max_j \deg g_j\), and \L{}ojasiewicz bound \(\max_j \max(0, -g_j(x)) \ge c_S \dist(x, S)^{\Loj_S}\) on \(B_R\) (\(c_S > 0\), \(\Loj_S \ge 1\)). Let \(P \in \R[x]\) have degree \(D_0\), \(|P(x)| \le M\) on \(B_R\), and \(P(x) \ge \eta > 0\) whenever \(x \in B_R\) and \(\dist(x, S) \le \rho\) (with \(\rho > 0\), \(\eta \le M\)). Put \(\delta_0 = \min\{1/2,\; c_S \rho^{\Loj_S}\}\). Then \(P \in \QM_r(g)\) for
\[
 r \;=\; O\!\left(n\Big(D_0 + \frac{d_g}{\delta_0}\log\frac{q M}{\eta\delta_0}\Big)^2 \frac{q M}{\eta} + r_0\right),
\]
with a universal implied constant.
\end{lemma}

\begin{proof}
Nonemptiness of \(S\) and \(R^2 - \|x\|_2^2 \in \QM_{r_0}(g)\) force \(q \ge 1\) and \(d_g \ge 1\). Set \(\alpha = \sqrt{\eta/(4q)}\), \(L = \frac{1}{2}\log\big(\frac{16q(2M+\eta)}{\eta\delta_0}\big)\), \(w = \delta_0/(2\sqrt{L})\), and
\[
 f(t) = 2\sqrt{2M + \eta}\,(t^2 + \delta_0^2)^{-1/4}\cdot \tfrac{1}{2}\operatorname{erfc}\!\Big(\frac{t + \delta_0/2}{w}\Big).
\]
Since \(q \ge 1\), \(M \ge \eta\), and \(\delta_0 \le 1/2\), we have \(L \ge \frac{1}{2}\log 96 > 2.28 > 2\). On the complex strip \(|\im z| \le \delta_0/2\), \(\re(z^2 + \delta_0^2) = (\re z)^2 - (\im z)^2 + \delta_0^2 \ge \frac{3}{4}\delta_0^2 > 0\), so the principal branch of \((z^2 + \delta_0^2)^{-1/4}\) is holomorphic with modulus \(\le (4/3)^{1/4}\delta_0^{-1/2} < 1.08\,\delta_0^{-1/2}\). Meanwhile, \(h(z) = \frac{1}{2} - \frac{1}{\sqrt{\pi}}\int_0^{(z+\delta_0/2)/w} e^{-\zeta^2}\,\dd\zeta\) is entire; integrating horizontally to \(x_0 = (\re z + \delta_0/2)/w\) and vertically by \(y_0 = (\im z)/w\) gives \(|h(z)| \le 1 + \frac{|y_0|}{\sqrt{\pi}}e^{y_0^2} \le 2 e^{2y_0^2}\) (as \(|y_0|/\sqrt{\pi} \le 1 + y_0^2 \le e^{y_0^2}\)).

Expand \(f(t) = a_0/2 + \sum_{j \ge 1} a_j T_j(t)\) on \([-1, 1]\), where \(a_j = \frac{1}{\pi}\int_{-\pi}^{\pi} f(\cos\theta)e^{\ii j\theta}\,\dd\theta\) by evenness of \(f(\cos\theta)\). Set \(\eta_E = \delta_0/3 \le 1/6\), so \(|\im\cos(\theta + \ii\eta_E)| \le \sinh\eta_E \le 1.01\,\eta_E < \delta_0/2\) and \(2\sinh^2\eta_E \le 2.5\,\eta_E^2\). Shifting the contour to \([-\pi, \pi] + \ii\eta_E\) (vertical sides cancel by \(2\pi\)-periodicity) yields
\[
 |a_j| \le 2 e^{-j\eta_E}\max_{|\im z|\le\sinh\eta_E}|f(z)|
 \le 9\sqrt{2M+\eta}\,\delta_0^{-1/2}\exp\!\Big(\frac{10 L}{9} - \frac{j\delta_0}{3}\Big).
\]
For \(j \ge 20 L/(3\delta_0)\), \(\frac{10 L}{9} \le \frac{j\delta_0}{6}\), so \(|a_j| \le 9\sqrt{2M+\eta}\,\delta_0^{-1/2} e^{-j\delta_0/6}\). Choosing
\[
 k = \left\lceil \frac{7}{\delta_0}\log\!\left(216\sqrt{\frac{q(2M+\eta)}{\eta}}\,\delta_0^{-3/2}\right)\right\rceil
\]
satisfies \(k \ge 20 L/(3\delta_0)\) and bounds the Chebyshev truncation tail of \(p(t) = a_0/2 + \sum_{j=1}^k a_j T_j(t)\) by
\[
 \|p - f\|_{\infty,[-1,1]} \le \sum_{j > k} |a_j| \le 9\sqrt{2M+\eta}\,\delta_0^{-1/2}\frac{e^{-k\delta_0/6}}{e^{\delta_0/6}-1} \le 54\sqrt{2M+\eta}\,\delta_0^{-3/2}e^{-k\delta_0/6} \le \frac{\alpha}{2}.
\]
We verify three pointwise estimates on \([-1, 1]\):
\begin{itemize}
\item On \([0, 1]\): \((t+\delta_0/2)/w \ge \sqrt{L}\) and \(\operatorname{erfc}(\sqrt{L}) \le e^{-L}\) give \(0 \le f(t) \le \sqrt{(2M+\eta)/\delta_0}\,e^{-L} = \alpha/2\), so \(|p(t)| \le \alpha\) and \(t\,p(t)^2 \le \alpha^2 = \eta/(4q)\).
\item On \([-1, -\delta_0]\): \((t+\delta_0/2)/w \le -\sqrt{L}\) and \(L > 2\) give \(\frac{1}{2}\operatorname{erfc}(\cdots) \ge 1 - \frac{1}{2}e^{-L} \ge 7/8\), while \((t^2+\delta_0^2)^{-1/4} \ge 2^{-1/4}(-t)^{-1/2}\); thus \(f(t) \ge \frac{7}{4}2^{-1/4}\sqrt{(2M+\eta)/(-t)} > 1.47\sqrt{(2M+\eta)/(-t)}\). Subtracting \(\alpha/2 \le \frac{1}{4}\sqrt{\eta} \le \frac{1}{4}\sqrt{(2M+\eta)/(-t)}\) gives \(p(t) \ge 1.22\sqrt{(2M+\eta)/(-t)}\), hence \((-t)\,p(t)^2 \ge 1.48(2M+\eta) > 2M + \eta\).
\item On all of \([-1, 1]\): \(|t|\,p(t)^2 \le 2|t|f(t)^2 + 2|t|(\alpha/2)^2 \le 8(2M+\eta)\frac{|t|}{\sqrt{t^2+\delta_0^2}} + \frac{1}{8}(2M+\eta) < 9(2M+\eta)\).
\end{itemize}

Define \(P_{\mathrm{ball}}(x) = P(x) - \sum_{j=1}^q p(g_j(x))^2 g_j(x)\). On \(B_R\): if \(\dist(x, S) \le \rho\), then \(P(x) \ge \eta\) while positive \(g_j(x)\) terms subtract at most \(q\cdot\frac{\eta}{4q} = \frac{\eta}{4}\) and negative \(g_j(x)\) terms are nonnegative, so \(P_{\mathrm{ball}}(x) \ge 3\eta/4\). If \(\dist(x, S) > \rho\), then some \(g_{j^*}(x) \le -\delta_0\) contributes \((-g_{j^*})p(g_{j^*})^2 \ge 2M + \eta\), so \(P_{\mathrm{ball}}(x) \ge -M + (2M+\eta) - \eta/4 \ge 3\eta/4\). Moreover, \(\|P_{\mathrm{ball}}\|_{\infty, B_R} \le M + 9q(2M+\eta) \le (27q + 1)M\) and \(1 \le D := \deg P_{\mathrm{ball}} \le \max\{D_0,\, (2k+1)d_g\}\). Applying Lemma~\ref{lem:ball-putinar} to \(\widetilde{P}(\tilde{x}) = P_{\mathrm{ball}}(R\tilde{x})\) on \(\B^n\) with \(r_{\mathrm{ball}} = \lceil \frac{4}{3}\pi^2 n D^2 (27q+1)M/\eta \rceil\) and substituting \(1 - \|x\|_2^2/R^2 \in \QM_{r_0}(g)\) yields \(P_{\mathrm{ball}} \in \QM_{2r_{\mathrm{ball}} + r_0 - 2}(g)\); since \(2r_{\mathrm{ball}} > (2k+1)d_g\), adding \(\sum_{j=1}^q p(g_j)^2 g_j\) places \(P \in \QM_{2r_{\mathrm{ball}} + r_0 - 2}(g)\), proving the bound. \qed
\end{proof}

\subsection{Proof of Theorem~\ref{thm:sos}}\label{app:sos-proof}

\begin{proofof}{Theorem~\ref{thm:sos}}
First note that fixed compact \(X\) automatically has nonempty interior: in discrete time \(F(x_0) + \eps\B \subset X\), while in continuous time the constant-input flow map \(w \mapsto x(t; w)\) from \(x_0 \in X\) has Jacobian \(D_w x(t)|_{w=0} = t\Id + O(t^2)\), which is invertible for small \(t > 0\) so the image of \(\eps\B\) contains an open ball in \(X\). Since \(\|F\|_{\infty,X} \le R\) (discrete) and \(\|f\|_{\infty,X} \le L\Delta\) (continuous, Appendix~\ref{app:normal}), norm equivalence on the finite-dimensional polynomial space \(\R_{\le d_F}[x]^n\) (resp.\ \(\R_{\le d_f}[x]^n\)) yields uniform bounds \(M_{\mathrm{ext}}, L_{\mathrm{ext}} = O_{\Cclass}(1)\) with \(\sup_{B_{2R}}\|F\|_2 \le M_{\mathrm{ext}}\), \(\Lip_{B_{2R}} F \le L_{\mathrm{ext}}\) (resp.\ \(\sup_{B_{2R}}\|f\|_2 + 1 \le M_{\mathrm{ext}}\), \(\Lip_{B_{2R}} f \le L_{\mathrm{ext}}\)).

In both models, define the fixed Archimedean ellipsoid
\[
 G_3(x, u) = \frac{1}{R^2}\big(R^2 - \|x\|_2^2\big) + 3\big(1 - \|u\|_2^2\big)
 = 4\left(1 - \Big\|\Big(\frac{x}{2R},\; \frac{\sqrt{3}}{2}u\Big)\Big\|_2^2\right)
 \in \QM_{r_0}(g^X, 1 - \|u\|_2^2),
\]
and set \(\mathcal{E} = \{G_3(x, u) \ge 0\} \supset X \times \B\). Every \((x, u) \in \mathcal{E}\) obeys \(\|x\|_2 \le 2R\) and \(\|u\|_2 \le 2/\sqrt{3}\), hence \(\|\frac{\eps}{2}u\|_2 \le \eps/\sqrt{3}\).

\paragraph{Discrete time.}
Put \(W = \max\{4R,\, M_{\mathrm{ext}} + 1\}\) (centered at \(a = 0\), so \(B_{2R} \subset [-W/2, W/2]^n\) and \(F(B_{2R}) + \B \subset [-W, W]^n\)), \(s = \min\{\sigma,\, \eps/[8(1 + L_{\mathrm{ext}})]\}\), \(\kappa = \lceil 8 J n W / s \rceil\), and \(\K = \cl(R_{3\eps/4})\) with \(\dist(\K, U) \ge s\) (Proposition~\ref{prop:disc-upper}). Apply Lemma~\ref{lem:jackson}(i) to the truncated \(1\)-Lipschitz function \(g_T(y) = \min\{\dist(y, \K),\, s\}\), obtaining \(Q\) of degree \(\le 2n(\kappa-1) = O_{\Cclass}(\eps^{-1})\) with \(|Q - g_T| \le s/8\) and \(0 \le Q \le s\) on \([-W, W]^n\). Set \(B = Q - s/2\) and \(\widetilde{B} = B/s \in [-1/2, 1/2]\) on \([-W, W]^n\).

For separation: if \(x \in B_R\) and \(\dist(x, I) \le s/4\), then \(\dist(x, \K) \le s/4\) gives \(Q(x) \le 3s/8\), so \(-\widetilde{B}(x) - \frac{1}{16} \ge \frac{1}{16}\) (with \(|-\widetilde{B} - \frac{1}{16}| \le \frac{9}{16} < 1\) on \(B_R\)). If \(\dist(x, U) \le s/4\), then \(\dist(x, \K) \ge 3s/4\) gives \(Q(x) \ge 5s/8\), so \(\widetilde{B}(x) - \frac{1}{16} \ge \frac{1}{16}\) (with \(|\widetilde{B} - \frac{1}{16}| \le \frac{9}{16} < 1\)). Applying Lemma~\ref{lem:loj-lift} to \(\mp \widetilde{B} - \frac{1}{16}\) with \(D_0 = O_{\Cclass}(\eps^{-1})\), \(M = 1\), \(\eta = 1/16\), \(\rho = s/4 = \Omega_{\Cclass}(\eps)\) (\(\delta_0 = \Omega_{\Cclass}(\eps^{\Loj})\)) and multiplying by \(s\) gives \(-B - s/16 \in \QM_{r_{\mathrm{sep}}}(g^I)\) and \(B - s/16 \in \QM_{r_{\mathrm{sep}}}(g^U)\) with \(r_{\mathrm{sep}} = O_{\Cclass}(\eps^{-2\Loj}\log^2(2/\eps))\). If \(S \in \{I, U\}\) is a positive-radius ball \(B(c_S, r_S)\) with \(r_S^2 - \|x - c_S\|_2^2 \in \QM_{r_0}(g^S)\), applying Lemma~\ref{lem:ball-putinar} directly to \((\mp \widetilde{B} - \frac{1}{16})(c_S + r_S\tilde{x})\) on \(\B^n\) and substituting \(r_S^2 - \|x - c_S\|_2^2 \in \QM_{r_0}(g^S)\) yields \(r_{\mathrm{sep}} = 2 r_{\mathrm{ball}} + r_0 - 2 = O_{\Cclass}(\eps^{-2})\).

For inductiveness: take \((x, u) \in \mathcal{E}\) and put \(y = F(x) + \frac{\eps}{2}u \in [-W, W]^n\). If \(\widetilde{B}(x) \le 1/8\), then \(g_T(x) \le 3s/4 < s\), so \(\dist(x, \K) \le 3s/4\); picking \(x^{(i)} \in R_{3\eps/4} \subset X \subset B_{2R}\) converging to a nearest point of \(\K\) to \(x\), we obtain
\[
 \limsup_{i \to \infty}\|y - F(x^{(i)})\|_2 \le \frac{\eps}{\sqrt{3}} + \frac{3}{4}L_{\mathrm{ext}} s \le \Big(\frac{1}{\sqrt{3}} + \frac{3}{32}\Big)\eps < \frac{3\eps}{4},
\]
so \(y \in R_{3\eps/4} \subset \K\) and \(-\widetilde{B}(y) \ge 3/8\). Set \(\sigma(t) = 4(2t+1)^2\) and \(P_{\mathrm{ind}}(x, u) = -\widetilde{B}(y) + \sigma(\widetilde{B}(x))\widetilde{B}(x) - \frac{1}{32}\). Writing \(t = \widetilde{B}(x) \in [-1/2, 1/2]\):
\begin{itemize}
\item On \(t \in [-1/2, 0]\): by three-term AM--GM, \((-4t)(2t+1)^2 \le \big(\frac{-4t + (2t+1) + (2t+1)}{3}\big)^3 = \frac{8}{27}\), so \(P_{\mathrm{ind}} \ge \frac{3}{8} - \frac{8}{27} - \frac{1}{32} = \frac{82}{1728} > \frac{1}{32}\).
\item On \(t \in [0, 1/8]\): \(\sigma(t)t \ge 0\) gives \(P_{\mathrm{ind}} \ge \frac{3}{8} - \frac{1}{32} = \frac{11}{32}\).
\item On \(t \in (1/8, 1/2]\): \(-\widetilde{B}(y) \ge -1/2\) gives \(P_{\mathrm{ind}} \ge -\frac{1}{2} + 4(\frac{1}{8})(\frac{5}{4})^2 - \frac{1}{32} = \frac{1}{4} > \frac{1}{32}\).
\end{itemize}
Moreover, \(\|P_{\mathrm{ind}}\|_{\infty,\mathcal{E}} \le \frac{1}{2} + 4(\frac{1}{2})2^2 + \frac{1}{32} < 9\) and \(\deg P_{\mathrm{ind}} \le \max\{\deg F, 3\}\deg B = O_{\Cclass}(\eps^{-1})\). Applying Lemma~\ref{lem:ball-putinar} to \(P_{\mathrm{ind}}(2R\tilde{x}, \frac{2}{\sqrt{3}}\tilde{u})\) on \(\B^{2n}\), substituting \(\frac{1}{4}G_3 \in \QM_{r_0}(g^X, 1-\|u\|_2^2)\), and multiplying by \(s\) yields~\eqref{eq:sos-disc} with \(r_{\mathrm{ind}} = 2 r_{\mathcal{E}} + r_0 - 2 = O_{\Cclass}(\eps^{-2})\).

\paragraph{Continuous time.}
Put \(W = 4R\) (at \(a = 0\), so \(B_{2R} \subset [-W/2, W/2]^n\)), recall \(\delta = \Omega_{\Cclass}(\eps)\) from Lemma~\ref{lem:normal}, and set
\[
 b = \min\!\left\{\frac{\delta}{4},\; \frac{\eps}{64(1 + L_{\mathrm{ext}})}\right\}, \qquad
 \kappa = \left\lceil \max\!\left\{1,\; \frac{8 W n J}{b},\; \frac{128 M_{\mathrm{ext}} n J}{\eps}\right\}\right\rceil, \qquad
 \lambda_B = \frac{128 M_{\mathrm{ext}}}{b^2}.
\]
Apply Lemma~\ref{lem:jackson} to the \(1\)-Lipschitz function \(g_T(y) = \min\{\dist(y, \K),\, 4b\}\), obtaining \(Q\) of degree \(\le 2n(\kappa-1) = O_{\Cclass}(\eps^{-1})\) with \(e \le b/8\), \(0 \le Q \le 4b\), and \(\|\nabla Q\|_2 \le 2/\sqrt{3}\) on \(B_{2R}\). Put \(B = Q - b\) and \(\widetilde{B} = B/b \in [-1, 3]\) on \(B_{2R}\).

For separation: on \(\{x \in B_R : \dist(x, I) \le b/2\}\), \(g_T(x) \le b/2\) gives \(Q(x) \le 5b/8\), so \(-\widetilde{B}(x) - \frac{3}{16} \ge \frac{3}{16}\) (with \(|-\widetilde{B} - \frac{3}{16}| \le \frac{51}{16} < 4\)); on \(\{x \in B_R : \dist(x, U) \le b\}\), \(\dist(x, \K) \ge 4b - b = 3b\) gives \(Q(x) \ge 23b/8\), so \(\widetilde{B}(x) - \frac{3}{16} \ge \frac{27}{16} > \frac{3}{16}\) (with \(|\widetilde{B} - \frac{3}{16}| < 3\)). Lemma~\ref{lem:loj-lift} (and Lemma~\ref{lem:ball-putinar} for positive-radius balls as above), multiplied by \(b\), certifies \(-B - \frac{3b}{16} \in \QM_{r_{\mathrm{sep}}}(g^I)\) and \(B - \frac{3b}{16} \in \QM_{r_{\mathrm{sep}}}(g^U)\) with the stated \(r_{\mathrm{sep}}\).

For inductiveness: consider \(P_{\mathrm{ind}}(x, u) = -\nabla B(x)\cdot(f(x) + \frac{\eps}{2}u) + \lambda_B B(x)^2 - \frac{\eps}{24}\) on \(\mathcal{E}\). Since \(g_T\) attains its global minimum \(0\) on \(\K\) and global maximum \(4b\) on \(\{\dist(\cdot,\K) \ge 4b\}\), Fermat's theorem gives \(\nabla g_T = 0\) a.e.\ on \(\K \cup \{\dist(\cdot,\K) \ge 4b\}\), while on the open set \(G = \{0 < \dist(\cdot,\K) < 4b\}\) we have \(g_T = \dist(\cdot,\K)\) and \(\nabla g_T(y) = (y-p)/\|y-p\|_2\) a.e.\ (with \(v\cdot f(p) \le -3\eps/4\) by Lemma~\ref{lem:normal}, valid for all \(y \notin \K\)). Take \((x, u) \in \mathcal{E}\) (so \(x \in B_{2R}\), \(\|\frac{\eps}{2}u\|_2 \le \eps/\sqrt{3}\), and \(\|f(x) + \frac{\eps}{2}u\|_2 \le M_{\mathrm{ext}}\)):
\begin{itemize}
\item \emph{Inside the collar \(|B(x)| \le b/8\):} \(g_T(x) \in [3b/4, 5b/4] < 4b\), so \(\dist(x, \K) \in [3b/4, 5b/4]\). By Markov's inequality, \(\Prob(Y \in \K) \le e/(3b/4) \le 1/6\) and \(\Prob(\dist(Y, \K) \ge 4b) \le e/(11b/4) \le 1/22\), whence \(\Prob(Y \in G) \ge 1 - \frac{1}{6} - \frac{1}{22} = \frac{26}{33}\). Using Lemma~\ref{lem:jackson}(ii) and \(L_{\mathrm{ext}}\) on \(B_{2R}\) just as in Proposition~\ref{prop:cont-upper},
\[
 \nabla B(x)\cdot\Big(f(x) + \frac{\eps}{2}u\Big)
 \le \frac{26}{33}\Big(-\frac{3}{4} + \frac{1}{\sqrt{3}}\Big)\eps + \frac{3}{2}L_{\mathrm{ext}} b + \frac{2 M_{\mathrm{ext}} n J}{\kappa}
 < -0.096\,\eps < -\frac{\eps}{12},
\]
and \(\lambda_B B(x)^2 \ge 0\) yields \(P_{\mathrm{ind}}(x, u) > \frac{\eps}{12} - \frac{\eps}{24} = \frac{\eps}{24}\).
\item \emph{Outside the collar \(|B(x)| > b/8\):} \(\lambda_B B(x)^2 > 2 M_{\mathrm{ext}}\) while \(|\nabla B(x)\cdot(f(x)+\frac{\eps}{2}u)| \le \frac{2}{\sqrt{3}}M_{\mathrm{ext}}\), so \(P_{\mathrm{ind}}(x, u) > (2 - \frac{2}{\sqrt{3}} - \frac{1}{24})M_{\mathrm{ext}} > 0.8 M_{\mathrm{ext}} \ge \frac{\eps}{24}\) (since \(M_{\mathrm{ext}} \ge 1 \ge \eps\)).
\end{itemize}
On \(\mathcal{E}\), \(\|P_{\mathrm{ind}}\|_{\infty,\mathcal{E}} \le (\frac{2}{\sqrt{3}} + 128\cdot 9 + \frac{1}{24})M_{\mathrm{ext}} < 1154 M_{\mathrm{ext}} = O_{\Cclass}(1)\) and \(\deg P_{\mathrm{ind}} \le \max\{\deg B - 1 + \deg f,\, 2\deg B\} = O_{\Cclass}(\eps^{-1})\). Applying Lemma~\ref{lem:ball-putinar} on \(\mathcal{E} \cong \B^{2n}\) with \(M/\eta = O_{\Cclass}(\eps^{-1})\) and substituting \(\frac{1}{4}G_3 \in \QM_{r_0}(g^X, 1-\|u\|_2^2)\) establishes~\eqref{eq:sos-cont} with \(r_{\mathrm{ind}} = 2 r_{\mathcal{E}} + r_0 - 2 = O_{\Cclass}(\eps^{-3})\). \qed
\end{proofof}

\end{document}